\documentclass{article}

\usepackage[T1]{fontenc}
\usepackage{microtype}
\usepackage{graphicx}
\usepackage{booktabs}
\usepackage{hyperref}

\usepackage[preprint]{icml2027}

\usepackage{amsmath,amssymb}
\usepackage{colortbl}
\usepackage{enumitem}
\usepackage{multirow}
\usepackage{etoolbox}
\usepackage{stfloats}
\usepackage{placeins}
\usepackage{tcolorbox}
\tcbuselibrary{skins,breakable}
\usepackage{inconsolata}
\usepackage{xspace}

\newtcolorbox{AIbox}[3][]{
  width=#2, title=#3, top=8pt, bottom=3pt,
  colback=white, colframe=black, colbacktitle=black, enhanced, center,
  attach boxed title to top left={yshift=-0.1in,xshift=0.15in},
  boxed title style={boxrule=0pt,colframe=white}, #1
}

\newenvironment{AIBox}[2][]{%
  \begin{AIbox}[#1]{\linewidth}{#2}%
}{\end{AIbox}}
\DeclareCaptionType{prompt}[Prompt][List of Prompts]

\newcommand{\methodname}{\textsc{{ReleaseSynth}}\xspace}
\newcommand{\versus}{\textit{vs.}\xspace}

\newcommand{\pp}{\,\textit{pp}\xspace}

\icmltitlerunning{ReleaseSynth: Scaling Data from Software Evolution for Long-Horizon Coding Agents}

\newcommand{\affiliationlogo}[1]{\raisebox{-2pt}{\includegraphics[height=10.5pt]{Logos/#1.png}}}
\newcommand{\logoinstitution}[2]{\textsuperscript{\affiliationlogo{#1}}\,#2}
\newcommand{\resourcelabel}[2]{%
  \mbox{\raisebox{-1pt}{\includegraphics[height=1em]{Logos/#1.png}}\,\textbf{#2}}%
}

\icmlsetsymbol{cuhk}{\affiliationlogo{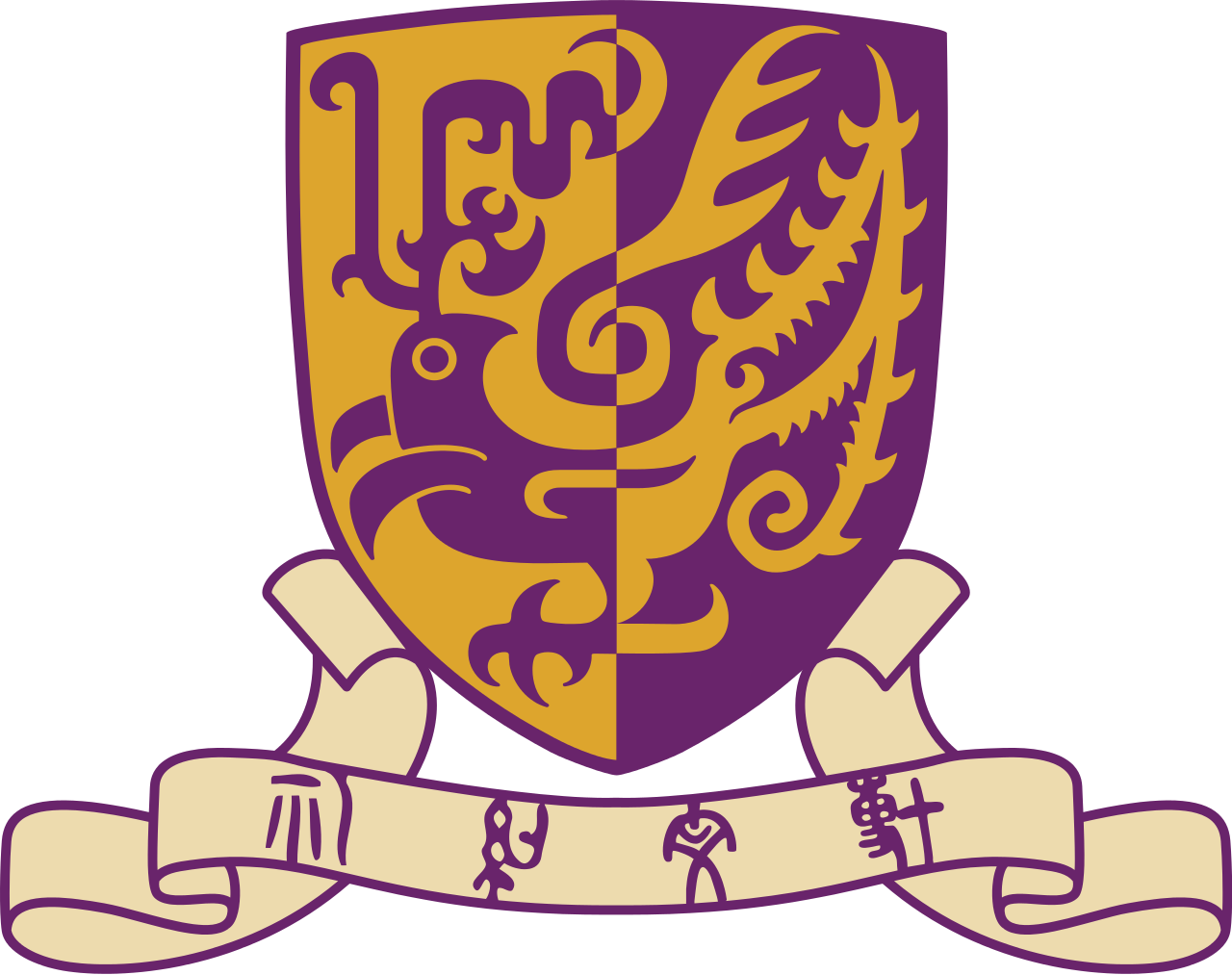}}
\icmlsetsymbol{vera}{\affiliationlogo{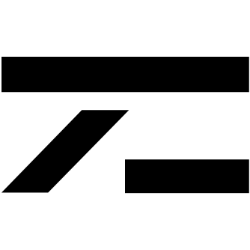}}
\icmlsetsymbol{independent}{\affiliationlogo{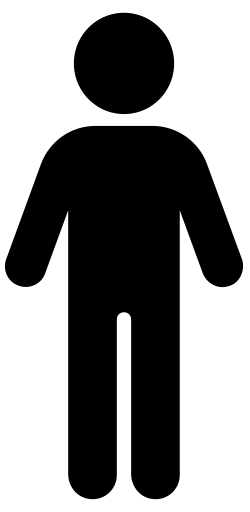}}
\icmlsetsymbol{jhu}{\affiliationlogo{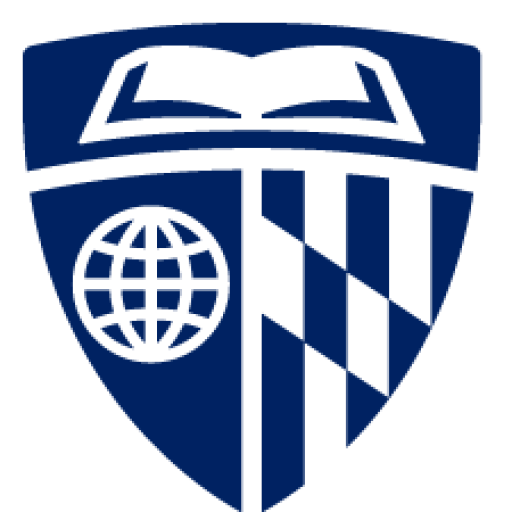}}
\icmlsetsymbol{sjtu}{\affiliationlogo{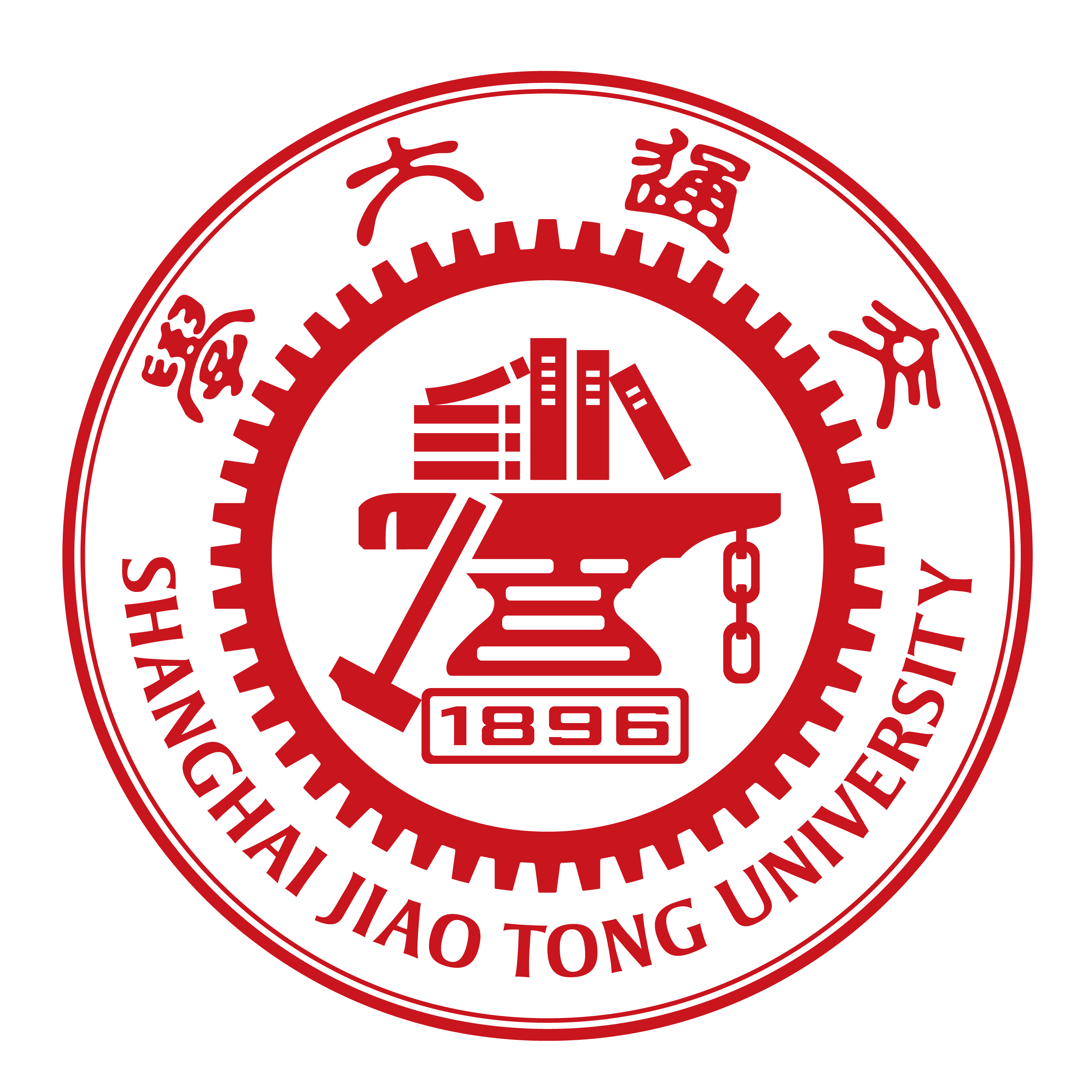}}
\icmlsetsymbol{corresponding}{\ensuremath{\dagger}}

\makeatletter
\renewcommand{\ICML@preprint}{\textit{Preprint.}}
\renewcommand{\printAffiliationsAndNotice}[1]{%
  \global\icml@noticeprintedtrue%
  #1%
}
\newcommand{\printPreprintNotice}{%
  \ifdefined\ispreprint
    {\let\thefootnote\relax
     \footnotetext{\hspace*{-\footnotesep}\Notice@String}}%
  \fi
}
\makeatother

\begin{document}

\twocolumn[{
  \icmltitle{\texorpdfstring{\methodname}{ReleaseSynth}: Scaling Data from Software Evolution\texorpdfstring{\\}{ }for Long-Horizon Coding Agents}

  \begin{icmlauthorlist}
    \ificmlshowauthors
      \large
      \icmlauthor{Man Ho Lam}{cuhk}\unskip,\quad
      \icmlauthor{Chaozheng Wang}{corresponding,cuhk}\unskip,\quad
      \icmlauthor{Zongjie Li}{vera}\unskip,\quad
      \icmlauthor{Ting Peng}{vera}\unskip,\quad
      \icmlauthor{Yulun Wu}{cuhk}\unskip,\\[2pt]
      \icmlauthor{Hange Liu}{independent}\unskip,\quad
      \icmlauthor{Jen{-}tse Huang}{jhu}\unskip,\quad
      \icmlauthor{Terry Yue Zhuo}{sjtu}\unskip,\quad
      \icmlauthor{Michael R. Lyu}{cuhk}\unskip\\[4pt]
      \logoinstitution{cuhk}{The Chinese University of Hong Kong}\qquad
      \logoinstitution{vera}{Vera Praxis Lab}\qquad
      \logoinstitution{independent}{Independent Researcher}\\[1pt]
      \logoinstitution{jhu}{Johns Hopkins University}\qquad
      \logoinstitution{sjtu}{Shanghai Jiao Tong University}\\[4pt]
      \printAffiliationsAndNotice{%
        {\normalsize
        \textsuperscript{\ensuremath{\dagger}} Corresponding author:
        \href{mailto:czwang23@cse.cuhk.edu.hk?cc=mhlam@link.cuhk.edu.hk}{\textcolor{black}{\texttt{czwang23@cse.cuhk.edu.hk}}}}
        }\\[8pt]
      \href{https://github.com/DonaldLamNL/ReleaseSynth}{\resourcelabel{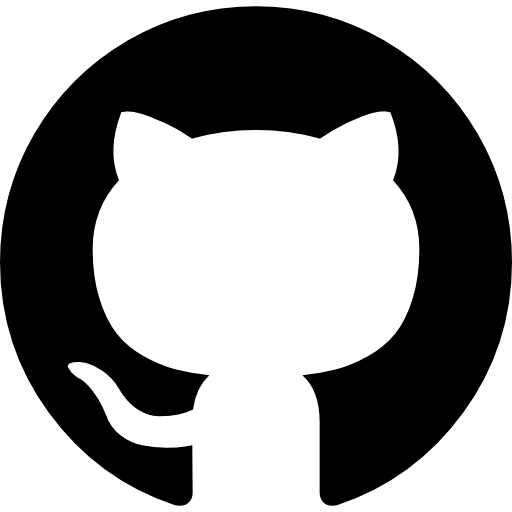}{GitHub Code}}\qquad
    \else
      \icmlauthor{}{anon}
      \icmlaffiliation{anon}{}
    \fi
  \end{icmlauthorlist}
  \icmlkeywords{Machine Learning, ICML}
  \vskip 0.3in
}]

\printPreprintNotice

\begin{abstract}
As coding-agent evaluation expands from issue resolution to long-horizon software development, existing training tasks mostly focus on single pull requests or small units of code.
Software releases capture development at a coarser grain and highlight core features, but a whole version transition is too large to serve as a training task.
We introduce \textbf{\methodname}, a pipeline that decomposes \emph{version transitions} into individual changes, extracts the feature seeds, and synthesizes them into executable training tasks.
From $8{,}604$ transitions in $6{,}062$ repositories, we use \methodname to construct $45{,}262$ tasks whose reference solutions have a median of $400$ changed lines across $7$ files.
Using DeepSeek-V4.1-Flash-1017 with Claude Code as a teacher, we successfully roll out $19{,}461$ of these tasks.
Fine-tuning Qwen3.6-27B, Qwen3.6-35B-A3B, and Qwen3.8-27B on them improves all three on DeepSWE v1.1, with Qwen3.6-27B rising from $13.3\%$ to $33.3\%$ (\textbf{\boldmath$+20.0$\pp}).
Training on feature implementation also improves Qwen3.6-27B on SWE-Bench Pro v2 ($+12.1$\pp), Terminal-Bench 2.1 ($+12.6$\pp), and NL2Repo-Bench ($+10.5$\pp), surpassing base Qwen3.8-27B.

\end{abstract}

\section{Introduction}
\label{sec:introduction}

As large language models become more capable, coding-agent evaluation expands from isolated issue resolution to long-horizon and from-scratch development~\cite{orlanski2026slopcodebench}.
Benchmarks such as LiveCodeBench~\cite{jain2025livecodebench} and BigCodeBench~\cite{zhuo2025bigcodebench} focus on task-level code generation, while CRUXEval~\cite{gu2024cruxeval} and CodeCrash~\cite{lam2025codecrash} evaluate code reasoning.
SWE-bench~\cite{jimenez2024swebench} extends evaluation to issue resolution in existing repositories.
More recent benchmarks demand larger implementation efforts, including complex issue resolution~\cite{deng2026swebenchpro}, substantial feature development~\cite{huang2026deepswe,zhou2026featurebench}, and from-scratch implementation~\cite{yang2026programbench,ding2026nl2repobench}.

Many pipelines construct SWE-bench-style training tasks by mining commits, issues and pull requests (PRs)~\cite{pan2025swegym,badertdinov2025swerebench,jain2025r2egym}, injecting bugs into repositories~\cite{yang2025swesmith}, or transplanting issues across repositories~\cite{wang2025swemirror}.
However, these repair tasks typically involve small and localized patches~\cite{deng2026swebenchpro,chen2026mindforge}, while CodeMidas reports larger reference patches for its feature-implementation tasks~\cite{ye2026codemidas}.
Nevertheless, when a user-facing feature spans several PRs, even a large patch from a single PR may cover only part of that feature~\cite{zhou2026featurebench}.
Besides, issue and PR discussions can be disorganized or reveal how the change was implemented~\cite{lam2026swechain,zhao2026scaleswe}.

A real version transition provides three sources of evidence for constructing a feature-implementation task.
(1) Release notes highlight changes that maintainers consider important to users, and a single entry can involve a capability delivered across several PRs.
(2) The changes in the diff between releases provide the upstream reference implementation.
(3) Upstream tests provide executable checks of the expected behavior.
Using these resources, we construct a task by \emph{masking a feature that maintainers have already integrated and shipped}.
We use the original implementation as the reference solution and verify that tests fail when the feature is masked and pass when it is restored.

We introduce \methodname, a pipeline that turns these release features into executable training tasks for long-horizon coding agents.
Building on DecompSynth from SWE-Chain~\cite{lam2026swechain}, we match release-note items to changed files and mask each selected feature in the newer release.
We synthesize $45{,}262$ tasks from $8{,}604$ transitions in $6{,}062$ repositories across $10$ programming languages.
Using DeepSeek-V4.1-Flash-1017~\cite{deepseekai2026v41flash1017} as the teacher, we collect $19{,}461$ successful rollouts.

Supervised fine-tuning (SFT) on these rollouts improves all three models on DeepSWE v1.1~\cite{huang2026deepswe}:
Qwen3.6-35B-A3B~\cite{qwen2026qwen3635bcard} from $0.0\%$ to $13.9\%$,
Qwen3.6-27B~\cite{qwen2026qwen3627bcard} from $13.3\%$ to $33.3\%$, a gain of $20.0$ percentage points (\textit{pp}), and
Qwen3.8-27B~\cite{qwen2026qwen38card} from $42.2\%$ to $46.3\%$ ($+4.1$\pp).
Beyond feature implementation, Qwen3.6-27B further improves on SWE-Bench Pro v2~\cite{dan2026swebenchprov2} ($+12.1$\pp), Terminal-Bench 2.1~\cite{merrill2026terminalbench} ($+12.6$\pp), and NL2Repo-Bench~\cite{ding2026nl2repobench} ($+10.5$\pp).
Our contributions include:
\begin{enumerate}[leftmargin=*]
    \item We introduce \methodname and synthesize $45{,}262$ feature-implementation tasks from $8{,}604$ version transitions for training long-horizon coding agents.
    \item All three fine-tuned models improve on DeepSWE v1.1 by up to $20.0$\pp. Even Qwen3.8-27B, the strongest backbone, gains $4.1$\pp.
    \item With feature-only fine-tuning, Qwen3.6-27B gains at least $10$\pp over its baseline on SWE-Bench Pro v2, Terminal-Bench 2.1, and NL2Repo-Bench, even surpassing the base Qwen3.8-27B.
\end{enumerate}

\section{\methodname}
\label{sec:methodology}
\begin{figure*}[t]
    \centering
    \includegraphics[width=1.0\linewidth]{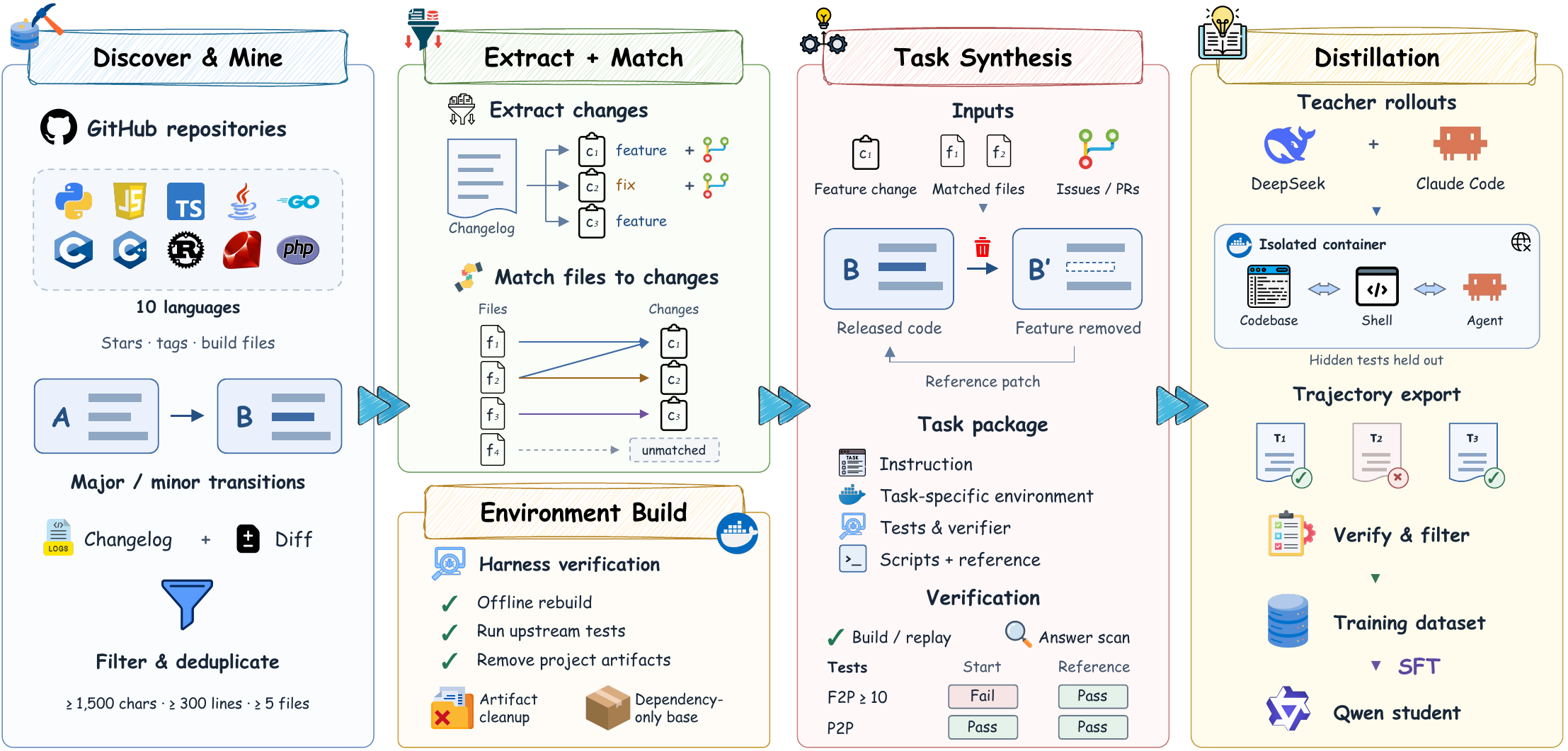}
    \caption{Overview of \methodname: synthesizing feature tasks from version transitions for SFT.}
    \label{fig:overview}
\end{figure*}

Figure~\ref{fig:overview} shows how \methodname synthesizes data from version transitions in four stages: mining transitions, preparing seeds for synthesis, synthesizing executable tasks, and distilling teacher rollouts for SFT of Qwen models.
The prompts for every step are listed in Appendix~\ref{app:prompts}.

\subsection{Mining and Filtering Version Transitions}
\label{sec:met:collection}
A version transition is a pair of releases $(A, B)$ of a repository, where $B$ is the first stable release of a major or minor version and $A$ is the latest stable release before it.
We collect open-source repositories with permissive licenses from GitHub in 10 programming languages and keep only major and minor transitions because they are likely to introduce new and large-scale functionality.
For each transition, we collect the release notes or changelogs from the release page and repository, and extract the code difference between $A$ and $B$.
We require at least $1{,}500$ characters of release notes, $300$ changed lines, and $5$ changed files.
We exclude repositories that lack build configurations or release tags, or appear on our exclusion list.
To avoid concentrating on a few prolific projects, we only retain the latest two major and two minor transitions per repository.

\subsection{Preparing for Task Synthesis}
\label{sec:met:preparation}
We mainly use DeepSeek-V4.1-Flash with the Codex scaffold~\cite{openai2025codex} to prepare seeds for task synthesis.

\paragraph{Change extraction.}
As release notes are non-standard, we use an agent to split each transition's release notes into individual changes.
For each change, the agent collects the original message from the notes, extends the description based on the codebase, and assigns change types.
In addition, we request the agent to search the repository history between $A$ and $B$ and collect the related issues and PRs as supplementary materials for synthesis.

\paragraph{File-level matching.}
We adapt the divide stage of DecompSynth in SWE-Chain from hunk-level to file-level matching.
Let $\mathcal{C}=\{c_1,\ldots,c_n\}$ denote the extracted changes and $\mathcal{F}$ the changed files (excluding vendored dependencies and build artifacts), with $\Delta_f$ denoting the diff of file $f$ between $A$ and $B$.
We split $\mathcal{F}$ into batches of bounded diff size.
For each batch $\mathcal{B}_j\subseteq\mathcal{F}$, the matching agent produces
\begin{equation}
\Phi_j = \pi^{\mathrm{match}}\!\left(\mathcal{C},\{\Delta_f\}_{f\in\mathcal{B}_j}\right),
\qquad \Phi_j:\mathcal{B}_j\rightarrow 2^{\mathcal{C}},
\label{eq:file-matching}
\end{equation}
where $\Phi_j(f)$ is the set of changes that file $f$ contributes to.
The agent can label a file as \emph{unmatched}, $\Phi_j(f)=\emptyset$, if it does not contribute to any change.
After merging the batch mappings into $\Phi$, we collect the files associated with change $c_i$ as
\begin{equation}
\mathcal{F}_i = \{\,f\in\mathcal{F}\mid c_i\in\Phi(f)\,\}.
\label{eq:change-files}
\end{equation}

\paragraph{Environment construction.}
As a transition can yield multiple tasks, we request the agent to prepare a reproducible Docker environment for release $B$ and share it with all tasks derived from that transition.
The agent installs the dependencies only and provides scripts to rebuild the project and run the transition-related tests.
For preliminary verification, we independently rebuild the project and run these tests in a separate container.
The environment keeps only the toolchain and dependencies, without any vendored dependencies, build artifacts, or project copies, so the solver cannot retrieve a removed implementation from them.

\paragraph{Feature selection.}
The above three steps produce $565{,}480$ changes from $13{,}734$ transitions, and we keep the $169{,}735$ feature changes.
To control the scale of the selected features, we compute the \emph{weighted line count} of each change $c_i$,
\begin{equation}
w(c_i) = \sum_{f\in\mathcal{F}_i} \frac{\ell(f)}{|\Phi(f)|},
\label{eq:weighted-lines}
\end{equation}
where $\ell(f)$ is the sum of added and deleted lines in source file $f$.
We keep the changes with $200 \le w(c_i) \le 5{,}000$, which leaves $58{,}425$ change seeds for synthesis after environment filtering.

\subsection{Synthesizing Development Tasks}
\label{sec:met:synthesis}
\paragraph{Task construction.}
We use DeepSeek-V4.1-Flash-1017 with Claude Code~\cite{anthropic2025claudecode} as the synthesis agent.
For each selected change $c_i$, the agent receives the codebase at $B$, the descriptions of the change (with the corresponding PRs and issues), and the code diff of its matched files $\mathcal{F}_i$.
It masks the feature by removing its implementation from the codebase and writes a task instruction that states the required behavior and public interfaces without revealing the implementation details.
To construct the test oracle, it masks existing tests related to the task and writes new hidden tests.
Finally, the agent provides a setup script for missing dependencies, a test script for running the tests, and a \emph{cleanup list} of paths to remove residual artifacts, such as vendored dependencies, build artifacts, and caches that contain copies of the removed code.
After the agent's edits, we extract a mask patch with Git that turns $B$ into the task's starting state.
We reverse the non-test changes to obtain the reference solution patch and combine the restored original tests with the new hidden tests into a test patch that serves as the test oracle.

\paragraph{Executable verification.}
We verify each synthesized task by executing it end to end.
We build the project in a fresh container and then run the hidden and restored tests on the starting state and again with the solution patch applied, yielding the fail-to-pass (\texttt{F2P}) and pass-to-pass (\texttt{P2P}) test sets.
We also include the existing tests that pass at $B$ during environment construction (\S\ref{sec:met:preparation}) and are left untouched by the mask, to strengthen regression testing.
We filter out tasks with fewer than $10$ \texttt{F2P} tests, and tasks whose reference solution does not pass every \texttt{F2P} and \texttt{P2P} test.

\paragraph{Leakage prevention.}
We design three safeguards to prevent leakage:
(1) besides the cleanup list, we design a gate that scans the environment for the removed code and returns the findings to the synthesis agent, which must either add the flagged paths to the cleanup list or justify why they do not leak the solution;
(2) we replace the git history with a single commit of the starting state, so that the implementation cannot be recovered from git commits; and
(3) we disable network access while the solver agent works, so that it cannot download the released project and search for the answer.

\subsection{Distilling Teacher Rollouts}
\label{sec:met:rollout}
\paragraph{Rollout collection.}
We use DeepSeek-V4.1-Flash-1017 with Claude Code (ver. \texttt{2.1.210}) as the teacher model to solve the tasks.
For each task, it receives the instruction and the starting state of the codebase, and then works in a container with 4 CPUs, 16 GB of memory, and a 3-hour timeout, without network access.
We disable the \texttt{Agent} (subagent), \texttt{WebSearch}, and \texttt{WebFetch} tools, and allow auto-compaction when the conversation reaches $170{,}000$ tokens with a hook that re-injects the task instruction after each compaction.
After the teacher finishes, we grade its solution in an isolated container with network access: we apply the solution, reset the test files and configurations, then apply the test patch and run the tests.
We only keep the rollout when every \texttt{F2P} and \texttt{P2P} test passes.

\paragraph{Training trajectory conversion.}
We convert each retained rollout into training trajectories that preserve the full interaction, including the system prompt, instruction prompt, responses, tool calls, and tool outputs.
A compacted rollout is split into separate trajectories for the work before compaction, the summary, and the continuation.
We discard rollouts that end abnormally, compacted rollouts with invalid summaries or broken continuations, and trajectories that exceed the student's context length.

\subsection {Data Scale and Statistics}
\label{sec:met:data}

\begin{figure*}[t]
    \centering
    \includegraphics[width=1.0\linewidth]{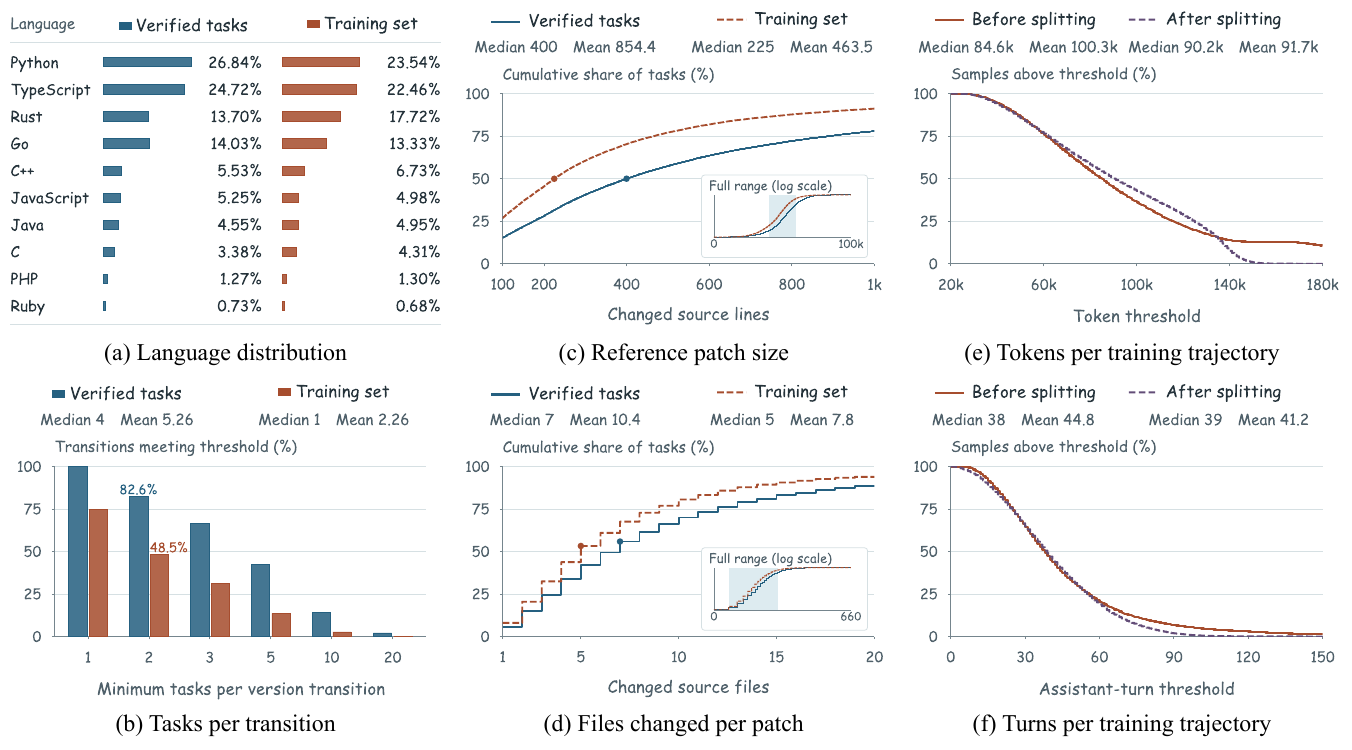}
    \caption{Dataset coverage, reference-patch sizes, and trajectory lengths of \methodname. (b) includes all $8{,}604$ transitions yielding verified tasks. (e) and (f) show lengths before splitting and after splitting compacted trajectories. Appendix~\ref{app:statistics} provides additional statistics.}
    \label{fig:stats}
\end{figure*}

Figure~\ref{fig:stats} summarizes the dataset coverage, reference-patch sizes, and training trajectory lengths of \methodname.

\paragraph{Dataset coverage.}
Overall, we synthesize $45{,}262$ verified tasks and retain $19{,}461$ training instances, covering $3{,}549$ major and $2{,}865$ minor version transitions from $4{,}838$ repositories across $10$ programming languages.
As shown in Figure~\ref{fig:stats}(a), TypeScript and Python form the largest language groups, followed by Rust and Go.
Furthermore, Figure~\ref{fig:stats}(b) shows that $82.6\%$ of transitions yielding verified tasks produce at least two tasks.

\paragraph{Implementation scope.}
We measure implementation scope based on the reference patches, counting added and deleted source lines (excluding tests, documentation, vendored dependencies, and build artifacts) in Figure~\ref{fig:stats}(c) and (d).
The reference solutions of our verified tasks have a median of $400$ changed lines across $7$ files.
Even our training dataset has a median of $225$ changed lines, which is \textasciitilde{}$1.6\times$ that of CodeMidas~\cite{ye2026codemidas} and the largest among the compared datasets (see Appendix~\ref{app:comparison} for detailed comparisons).
These statistics show that tasks synthesized by \methodname involve substantial multi-file long-horizon implementation, supporting version transitions as a source of large-scale tasks centered on complete features already integrated into releases.

\paragraph{Training trajectory lengths.}
Figure~\ref{fig:stats}(e) and (f) show token and turn counts before and after splitting.
Teacher rollouts for $2{,}541$ ($13.1\%$) of the $19{,}461$ training instances undergo compaction at least once.
For these instances, we retain the history before compaction, the summary, and the continuation separately, yielding $25{,}422$ training trajectories in total.
These trajectories contain $91.7$k tokens and $41.2$ assistant turns on average, with the second-highest reported median token count among the compared datasets (Appendix~\ref{app:comparison}).
They provide supervision for extended implementation workflows, including tool interactions, context summarization, and continuation after compaction.
\begin{table*}[!t]
\centering
\small
\caption{Main results of \methodname (\%). Our scores average $3$ runs with Claude Code, while scaffolds vary across baselines. NL2Repo-Bench reports mean test pass rate and the other benchmarks report pass@1. Baseline sources appear in Appendix~\ref{app:score-sources}. $-$ denotes unreported or inapplicable values.}
\label{tab:results}
\setlength{\tabcolsep}{4pt}
\renewcommand{\arraystretch}{1.08}
\begin{tabular*}{\linewidth}{@{\extracolsep{\fill}}llcccc@{}}
\toprule
\multicolumn{2}{l}{} & \multicolumn{1}{c}{\textit{In-domain}} & \multicolumn{3}{c}{\textit{Cross-task generalization}} \\
\cmidrule(lr){3-3}\cmidrule(lr){4-6}
 & & \textbf{DeepSWE} & \textbf{SWE-Bench} & \textbf{Terminal-} & \textbf{NL2Repo-} \\
\textbf{Model / backbone} & \textbf{Params} & \textbf{v1.1} & \textbf{Pro v2} & \textbf{Bench 2.1} & \textbf{Bench} \\
\midrule
\multicolumn{6}{>{\columncolor{black!10}}l}{\textit{Frontier models}} \\
Gemini 3.8 Flash & $-$ & $73.7$ & $94.9$ & $89.4$ & $-$ \\
Claude Opus 5 & $-$ & $74.0$ & $99.4$ & $89.1$ & $75.3$ \\
GPT-5.6 Sol & $-$ & $73.0$ & $95.5$ & $88.8$ & $56.8$ \\
Kimi K3 & 2.8T-A104B & $67.5$ & $97.7$ & $88.3$ & $58.0$ \\
Qwen3.8-Max & 2.4T-A95B & $56.6$ & $-$ & $86.6$ & $55.9$ \\
LongCat-2.5 & 1.6T-A48B & $64.6$ & $-$ & $88.4$ & $60.5$ \\
GLM-5.3 & 744B-A40B & $66.9$ & $95.6$ & $88.2$ & $58.0$ \\
DeepSeek-V4.1-Flash-1017 & 552B-A16B & $77.0$ & $-$ & $81.8$ & $68.2$ \\
MiniMax-M3.1-Flash & 428B-A23B & $73.7$ & $96.6$ & $-$ & $61.2$ \\
\midrule
\multicolumn{6}{>{\columncolor{black!10}}l}{\textit{Other reported models}} \\
Beam 1.0 & 501B-A23B & $43.3$ & $-$ & $80.1$ & $49.4$ \\
Sage S2.1 Flash & 320B-A18B & $67.9$ & $-$ & $87.9$ & $57.2$ \\
CodeMidas & 310B-A15B & $21.7$ & $-$ & $72.2$ & $-$ \\
Laguna S 2.1 & 118B-A8B & $40.4$ & $-$ & $70.2$ & $-$ \\
Ornith-1.5-35B-A3B & 35B-A3B & $22.0$ & $-$ & $68.5$ & $46.2$ \\
Ornith-1.0-35B-A3B & 35B-A3B & $0.0$ & $-$ & $64.2$ & $34.6$ \\
Nanbeige4.3-33B & 33B & $65.5$ & $-$ & $80.9$ & $53.0$ \\
DaisyRose-27B & 27B & $46.2$ & $94.7$ & $75.5$ & $-$ \\
MindForge-27B & 27B & $15.9$ & $-$ & $-$ & $23.5$ \\
\midrule
\multicolumn{6}{>{\columncolor{black!10}}l}{\textit{Qwen backbones}} \\
\multirow{2}{*}{Qwen3.6-35B-A3B} & Base & $0.0$ & $73.3$ & $52.5$ & $29.4$ \\
 & \methodname & $13.9\,{\scriptstyle\textcolor[HTML]{22543D}{(+13.9)}}$ & $86.5\,{\scriptstyle\textcolor[HTML]{22543D}{(+13.2)}}$ & $62.5\,{\scriptstyle\textcolor[HTML]{22543D}{(+10.0)}}$ & $40.9\,{\scriptstyle\textcolor[HTML]{22543D}{(+11.5)}}$ \\
\addlinespace[3pt]
\multirow{2}{*}{Qwen3.6-27B} & Base & $13.3$ & $81.6$ & $63.4$ & $36.2$ \\
 & \methodname & $33.3\,{\scriptstyle\textcolor[HTML]{22543D}{(+20.0)}}$ & $93.7\,{\scriptstyle\textcolor[HTML]{22543D}{(+12.1)}}$ & $76.0\,{\scriptstyle\textcolor[HTML]{22543D}{(+12.6)}}$ & $46.7\,{\scriptstyle\textcolor[HTML]{22543D}{(+10.5)}}$ \\
\addlinespace[3pt]
\multirow{2}{*}{Qwen3.8-27B} & Base & $42.2$ & $91.3$ & $73.0$ & $42.3$ \\
 & \methodname & $46.3\,{\scriptstyle\textcolor[HTML]{22543D}{(+4.1)}}$ & $94.0\,{\scriptstyle\textcolor[HTML]{22543D}{(+2.7)}}$ & $81.3\,{\scriptstyle\textcolor[HTML]{22543D}{(+8.3)}}$ & $48.3\,{\scriptstyle\textcolor[HTML]{22543D}{(+6.0)}}$ \\
\bottomrule
\end{tabular*}
\end{table*}

\section{Experimental Setup}
\label{sec:experimental}

\subsection{Training}
\label{sec:exp:training}
We conduct SFT on the MoE model Qwen3.6-35B-A3B and the dense models Qwen3.6-27B and Qwen3.8-27B, updating all language-model parameters and keeping the vision encoder frozen.
Each model is trained for $3$ epochs, using MS-Swift~\cite{zhao2025swift} with its Megatron backend~\cite{shoeybi2019megatron}.
We use packed sequences with a maximum length of $262{,}144$ tokens and a global batch size of $8$.
We optimize with AdamW ($\beta_1=0.9$, $\beta_2=0.95$), a weight decay of $0.1$, and gradient clipping at $1.0$.
We warm up the learning rate to $10^{-5}$ over the first $5\%$ of training, followed by cosine decay to $5\times10^{-7}$.
See Appendix~\ref{app:training} for more training details.

\subsection{Evaluation}
\label{sec:exp:evaluation}
\paragraph{Benchmark Evaluations.}
We mainly evaluate our models on DeepSWE v1.1 because its tasks share the same long-horizon feature-implementation setting as our training data.
We use it to assess whether SFT improves agents' ability to implement new features in codebases.
To evaluate cross-task generalization, we additionally evaluate models on SWE-Bench Pro v2 for issue resolution, Terminal-Bench 2.1 for terminal workflows, and NL2Repo-Bench for from-scratch development.

\paragraph{Evaluation Configurations.}
We use Claude Code \texttt{2.1.210} as the evaluation scaffold, and disable \texttt{Agent}, \texttt{WebSearch}, and \texttt{WebFetch} tools.
We set a maximum output of $64$k tokens per response and auto-compaction at $170$k tokens.
For Terminal-Bench 2.1, we use a Harbor Adapters configuration~\cite{shi2026harboradapters} that restricts outbound network access to an allowlist.
Per-benchmark resources, time limits, and network policies are detailed in Appendix~\ref{app:benchmark-config}.
For the main evaluations, we conduct $3$ runs ($N=3$) per model on every benchmark and report the average fraction of hidden tests passed on NL2Repo-Bench and average pass@1 on the others.
\section{Results}
\label{sec:results}

Table~\ref{tab:results} presents the DeepSWE v1.1, SWE-Bench Pro v2, Terminal-Bench 2.1, and NL2Repo-Bench results of three models fine-tuned on \methodname.
We compare against reported scores of their base models and other coding models under their scaffolds and evaluation settings.

\subsection{Feature Implementation on DeepSWE}
\label{sec:res:deepswe}
All models improve upon their baselines:
(1) Qwen3.6-35B-A3B reaches $13.9\%$, while its base model solves none of the tasks;
(2) Qwen3.6-27B rises from $13.3\%$ to $33.3\%$ ($+20.0$\pp), reaching $2.5\times$ its baseline score; and
(3) Qwen3.8-27B, the strongest base model, slightly improves from $42.2\%$ to $46.3\%$ ($+4.1$\pp),
showing that \methodname benefits models with different initial capabilities.
Compared with existing synthesis methods, \methodname also achieves substantially higher scores.
On the same Qwen3.6-27B base model, it achieves \textasciitilde{}$2\times$ the score of MindForge-27B, and exceeds CodeMidas, which trains a 310B-A15B model with reinforcement learning (RL).
In addition, Qwen3.8-27B + \methodname performs comparably to DaisyRose-27B, which is trained with RL.
The improvements indicate that feature-scale tasks from version transitions are effective training data for long-horizon feature implementation, even without RL.

\begin{AIbox}{\linewidth}{Key Finding: \textbf{Feature Implementation}}
{
\methodname improves all three models on DeepSWE v1.1 by up to $20.0$\pp, showing that feature-scale tasks from version transitions are effective for long-horizon feature implementation.
}
\end{AIbox}

\subsection{Cross-Task Generalization}
\label{sec:res:generalization}

\begin{table}[tbp]
\centering
\small
\caption{Terminal-Bench 2.1 pass@1 (\%) for models trained on synthetic tasks. Baseline sources appear in Appendix~\ref{app:score-sources}.}
\label{tab:transfer-results}
\setlength{\tabcolsep}{4pt}
\renewcommand{\arraystretch}{1.08}
\begin{tabular*}{\linewidth}{@{\extracolsep{\fill}}llr@{}}
\toprule
\textbf{Model} & \textbf{Base model} & \textbf{Pass@1 (\%)} \\
\midrule
CodeMidas             & MiMo-V2.5         & $72.2$ \\
CalibForge-35B-A3B    & Qwen3.5-35B-A3B   & $47.6$ \\
RepoHorizen-35B-A3B   & Qwen3.5-35B-A3B   & $40.5$ \\
TerminalHorizon-27B   & Qwen3.5-27B       & $60.7$ \\
Terminal-Universe-27B & Qwen3.5-27B       & $58.2$ \\
\midrule
\multirow{3}{*}{\methodname}
                      & Qwen3.6-35B-A3B   & $62.5$ \\
                      & Qwen3.6-27B       & $76.0$ \\
                      & Qwen3.8-27B       & $\mathbf{81.3}$ \\
\bottomrule
\end{tabular*}
\end{table}

We further evaluate cross-task generalization.
Table~\ref{tab:results} shows that all three models improve upon the reported scores of their base models on all three benchmarks.
Two Qwen3.6 models gain at least $10$\pp on every benchmark, and Qwen3.8-27B still gains $2.7$ to $8.3$\pp, showing that the benefits of data from \methodname extend far beyond feature implementation.
In particular, Qwen3.6-27B surpasses the Qwen3.8-27B baseline on all three benchmarks after training on \methodname data.
Furthermore, Qwen3.8-27B + \methodname outperforms the RL-trained DaisyRose-27B on Terminal-Bench 2.1 and reaches comparable performance on SWE-Bench Pro v2.

Among these benchmarks, prior synthesis methods mostly report Terminal-Bench 2.1 results, as SWE-Bench Pro v2 was released only recently and NL2Repo-Bench is rarely reported.
We therefore compare our results with theirs on this benchmark in Table~\ref{tab:transfer-results}.
Although \methodname includes no terminal task, fine-tuned Qwen3.6-27B surpasses all of them on Terminal-Bench 2.1.
These results show that SFT on feature-implementation tasks synthesized by \methodname strengthens general coding-agent capabilities across different software development workflows.

\begin{AIbox}{\linewidth}{Key Finding: \textbf{Generalization}}
{
\begin{itemize}[leftmargin=-0.5pt]
    \item The gains from \methodname extend far beyond feature implementation: both Qwen3.6 models gain at least $10$\pp on all three benchmarks, and even Qwen3.8-27B still improves by up to $8.3$\pp.
    \item Qwen3.6-27B + \methodname outperforms the base Qwen3.8-27B on all three benchmarks.
\end{itemize}
}
\end{AIbox}

\subsection{Test-Level Analysis on DeepSWE}
\label{sec:res:testlevel}
Since a DeepSWE task is resolved only when all \texttt{F2P} and \texttt{P2P} tests pass, the success rate cannot fully capture partial progress on unresolved tasks~\cite{huang2026deepswe}.
This matters because DeepSWE tasks contain a median of $44$ \texttt{F2P} tests (see Table~\ref{tab:deepswe-test-counts} for more details).
We therefore analyze the results at the test level to assess where the unresolved tasks fall short.

\begin{figure*}[!t]
    \centering
    \includegraphics[width=0.80\linewidth]{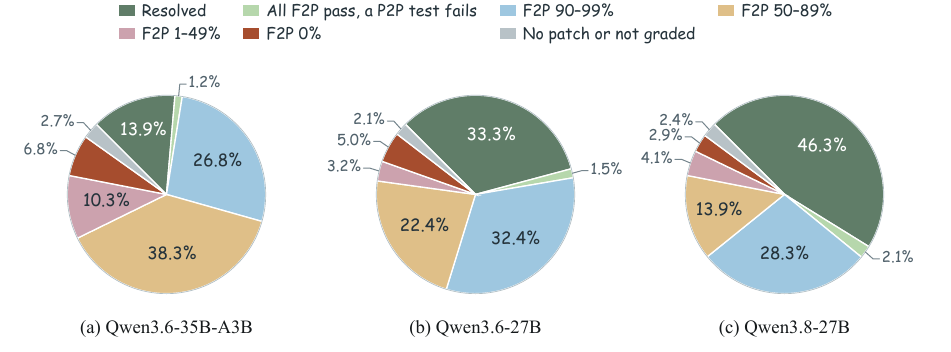}
    \caption{DeepSWE v1.1 task outcomes of the fine-tuned models by \texttt{F2P} pass rate, pooled across $3$ runs.}
    \label{fig:deepswe-f2p}
\end{figure*}

Figure~\ref{fig:deepswe-f2p} shows the distribution of tasks by \texttt{F2P} pass rate, and Table~\ref{tab:deepswe-tests} summarizes the test-level results.
At this level, three models pass $72.7\%$ to $87.4\%$ of \texttt{F2P} tests per task on average, compared with task-level success rates of $13.9\%$ to $46.3\%$.
Many unresolved tasks are near misses, with the median unresolved task failing only $3$ to $7$ of its \texttt{F2P} tests.
In addition, all \texttt{P2P} tests still pass in $84.5\%$ to $89.5\%$ of unresolved tasks, indicating that regressions are not the main reason for failure.
Finally, pass@3 reaches $30.1\%$ to $74.3\%$, revealing that models can resolve more tasks but cannot complete them consistently, so many tasks unresolved in one run are resolved in another.
These results show substantial implementation progress and the potential for further gains through more consistent task completion.

\begin{AIbox}{\linewidth}{Key Finding: \textbf{Test-Level Analysis}}
{
\begin{itemize}[leftmargin=-0.5pt]
    \item Task-level success rates do not fully capture substantial partial progress: the models pass $72.7\%$--$87.4\%$ of \texttt{F2P} tests on average.
    \item The models can resolve more tasks but not consistently, reaching up to $74.3\%$ at pass@3.
\end{itemize}
}
\end{AIbox}

\begin{table*}[!t]
\centering
\small
\caption{DeepSWE v1.1 test-level results. Single-run scores are mean $\pm$ standard deviation over $3$ runs. Failed \texttt{F2P} is the pooled median failed-test count among unresolved tasks. Other values are percentages. Any of $3$ runs counts a task or test passing in at least one run.}
\label{tab:deepswe-tests}
\setlength{\tabcolsep}{4pt}
\renewcommand{\arraystretch}{1.08}
\begin{tabular*}{\linewidth}{@{\extracolsep{\fill}}lcccccc@{}}
\toprule
 & \multicolumn{2}{c}{\textbf{Single run}} & \multicolumn{2}{c}{\textbf{Unresolved tasks}} & \multicolumn{2}{c}{\textbf{Any of 3 runs}} \\
\cmidrule(lr){2-3} \cmidrule(lr){4-5} \cmidrule(lr){6-7}
\textbf{Model} & \textbf{pass@1} & \textbf{\texttt{F2P}} & \textbf{failed \texttt{F2P}} & \textbf{All \texttt{P2P} pass} & \textbf{pass@3} & \textbf{\texttt{F2P}} \\
\midrule
Qwen3.6-35B-A3B + \methodname & $13.9_{\pm 2.2}$ & $72.7_{\pm 1.9}$ & $7$ & $84.9$ & $30.1$ & $87.6$ \\
Qwen3.6-27B + \methodname & $33.3_{\pm 2.2}$ & $84.1_{\pm 2.5}$ & $4$ & $84.5$ & $57.5$ & $94.8$ \\
Qwen3.8-27B + \methodname & $46.3_{\pm 2.0}$ & $87.4_{\pm 3.4}$ & $3$ & $89.5$ & $74.3$ & $98.1$ \\
\bottomrule
\end{tabular*}
\end{table*}

\begin{table}[t]
\centering
\small
\caption{DeepSWE v1.1 results across scaffolds (\%), averaged over $3$ runs for Claude Code and $1$ run otherwise.}
\label{tab:scaffold-results}
\setlength{\tabcolsep}{4pt}
\renewcommand{\arraystretch}{1.08}
\begin{tabular*}{\linewidth}{@{\extracolsep{\fill}}lccc@{}}
\toprule
Scaffold & \shortstack{Qwen3.6\\35B-A3B} & \shortstack{Qwen3.6\\27B} & \shortstack{Qwen3.8\\27B} \\
\midrule
Claude Code & $13.9$ & $33.3$ & $46.3$ \\
OpenCode & $10.6$ & $31.0$ & $48.7$ \\
Codex & $9.7$ & $26.5$ & $42.5$ \\
mini-swe-agent ($64$k) & $6.2$ & $21.2$ & $41.6$ \\
mini-swe-agent ($32$k) & $8.0$ & $26.5$ & $48.7$ \\
\bottomrule
\end{tabular*}
\end{table}

\subsection{Cross-Scaffold Generalization}
\label{sec:res:scaffolds}

\begin{figure*}[!t]
    \centering
    \includegraphics[width=\linewidth]{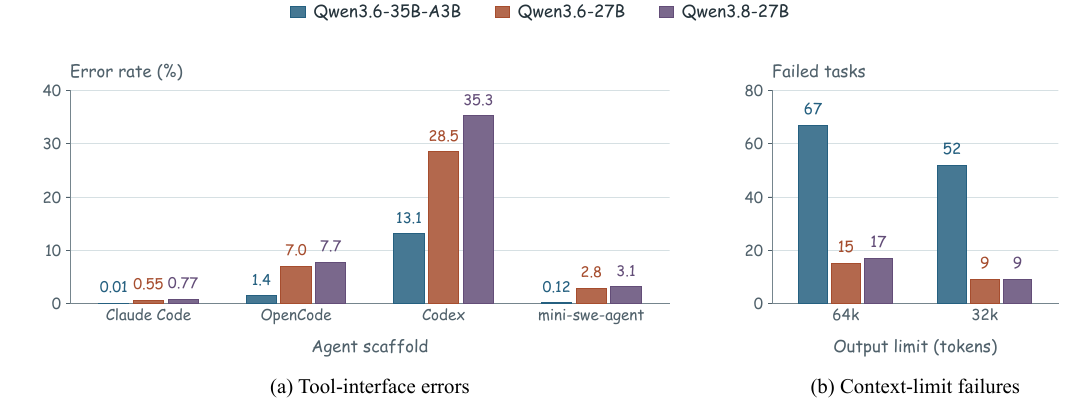}
    \caption{DeepSWE v1.1 scaffold diagnostics: (a) tool-interface errors per model response with a $64$k output limit and (b) context-limit failures with mini-swe-agent. Results use $1$ run, except Claude Code in (a), which pools $3$ runs.}
    \label{fig:scaffold-diagnostics}
\end{figure*}

To examine performance beyond Claude Code, we evaluate three fine-tuned models with OpenCode \texttt{2.2.5}~\cite{opencode2025opencode}, Codex \texttt{0.114.0}, and mini-swe-agent \texttt{2.4.6}~\cite{yang2024sweagent}.
Following Claude Code's empty-response recovery setting, we add one continuation attempt for reasoning-only responses in OpenCode and Codex, and retain mini-swe-agent's native error feedback.
Table~\ref{tab:scaffold-results} shows that all three fine-tuned models exceed their baselines in Table~\ref{tab:results} ($32$k output limit for mini-swe-agent).
In particular, the models nearly match their Claude Code performance with OpenCode (within $3.3$\pp).
To understand the remaining gaps, we measure the fraction of model responses containing tool calls rejected for invalid names or arguments (Figure~\ref{fig:scaffold-diagnostics}(a)).
Training on a single scaffold leaves the models less familiar with other tool interfaces, as reflected in error rates below $0.8\%$ with Claude Code \versus $13.1\%$ to $35.3\%$ with Codex.
Overall, the data from \methodname improve the models' feature implementation capabilities even with other scaffolds, although their tool-use efficiency on these scaffolds may be lower.

Compaction is important for sustaining long-horizon coding, as accumulated inputs, tool outputs, and interaction history can exhaust the model's context window.
To examine whether performance persists without compaction, we use mini-swe-agent and reduce the maximum output length to $32$k, leaving more (\textasciitilde{}$230$k) tokens for input history.
Figure~\ref{fig:scaffold-diagnostics}(b) shows that context-limit failures decrease for all three models, while Table~\ref{tab:scaffold-results} shows that they all achieve higher success rates with the $32$k output limit.
In particular, Qwen3.8-27B + \methodname reaches $48.7\%$ without compaction.
These results highlight the importance of context management for long-horizon coding and show that the capabilities learned from \methodname remain effective without compaction.

\begin{AIbox}{\linewidth}{Key Finding: \textbf{Cross Scaffolds}}
{
\begin{itemize}[leftmargin=-0.5pt]
    \item The capabilities learned from \methodname transfer beyond the Claude Code scaffold.
    \item The gains from \methodname persist even without compaction.
\end{itemize}
}
\end{AIbox}

\section{Related Work}
\label{sec:related}

\paragraph{Executable task synthesis.}
SWE-Gym~\cite{pan2025swegym}, SWE-rebench~\cite{badertdinov2025swerebench}, and R2E-Gym~\cite{jain2025r2egym} derive executable tasks from commits, PRs and issues.
SWE-smith~\cite{yang2025swesmith} and SWE-Mirror~\cite{wang2025swemirror} expand repair data through fault injection and issue transplantation.
For feature development, SWE-Dev~\cite{du2025swedev} uses developer-authored tests, while Change2Task~\cite{qi2026change2task} reverses historical PR changes on maintained revisions.
CodeMidas~\cite{ye2026codemidas} synthesizes specifications and tests from implemented functionality to construct RL environments.

\paragraph{Tasks from software evolution.}
SWE-EVO~\cite{thai2026sweevo} and RoadmapBench~\cite{xu2026roadmapbench} evaluate release upgrades, while SWE-CI~\cite{chen2026sweci} and SWE-Milestone~\cite{deng2026swemilestone} study CI iterations and dependent milestones.
FeatureArc~\cite{wang2026featurearc} evaluates successive feature extensions, and SWE-Journey~\cite{deng2026swejourney} studies long-horizon development through multi-turn interaction.
SWE-Chain~\cite{lam2026swechain} aligns release notes with diff hunks through DecompSynth, which we adapt to file-level matching for synthesizing tasks.

\paragraph{Trajectory distillation.}
Scale-SWE~\cite{zhao2026scaleswe}, SWE-Stream~\cite{liu2026swestream}, and SWE-Crafter~\cite{liu2026swecrafter} distill teacher trajectories for repository tasks.
SWE-Lego~\cite{tao2026swelego} refines SFT with error masking and curriculum learning, while SERA~\cite{shen2026sera} uses soft verification.
Open-SWE-Traces~\cite{ahmad2026openswetraces} targets multilingual distillation, and OpenThoughts-Agent~\cite{raoof2026openthoughtsagent} studies agentic data curation.
Terminal-Universe~\cite{wu2026terminaluniverse} reconstructs environments from trajectories, TerminalHorizon~\cite{zou2026terminalhorizon} extends terminal workflows, and MindForge~\cite{chen2026mindforge} distills program construction from documentation and reference executables.

\section{Conclusion}
\label{sec:conclusion}
We introduced \methodname, a pipeline that decomposes software version transitions into feature-implementation tasks by masking features already integrated into releases.
We synthesize $45{,}262$ verified tasks across $10$ programming languages, with a median reference patch of $400$ changed lines across $7$ files.
Using successful teacher rollouts from $19{,}461$ tasks, SFT alone improves all three Qwen models over their baseline scores, with gains of up to $20.0$\pp on DeepSWE.
The benefits extend beyond feature implementation to issue resolution, terminal workflows, and from-scratch development.
The learned capabilities also transfer across agent scaffolds and remain effective without compaction.
These results show that \methodname can turn version transitions into large-scale tasks centered on complete features and strengthen general coding-agent capabilities through training on the synthesized data.

\section{Limitations}
\label{sec:limitations}
\methodname currently covers $10$ programming languages, with limited representation of PHP and Ruby.
Due to time and resource constraints, we use a single teacher model and do not conduct data scaling experiments.
Our task synthesis focuses on feature implementation, leaving other matched changes, such as bug fixes, breaking changes, and dependency updates, unused for task synthesis.
Our training experiments are limited to SFT, and we leave RL on the synthesized tasks to future work.

\bibliography{reference}
\bibliographystyle{icml2027}

\clearpage
\appendix
\onecolumn

\section{Comparison with Existing Methods}
\label{app:comparison}

As summarized in \S~\ref{sec:met:data}, \methodname provides $45{,}262$ verified feature-implementation tasks from $6{,}062$ repositories across $10$ programming languages.
Table~\ref{tab:dataset-comparison} compares task types and dataset scale, while Table~\ref{tab:task-scale} compares implementation scope and trajectory length.
SWE-Dev and CodeMidas also target feature implementation, while \methodname has the most tasks and repositories among the compared feature-implementation datasets.
Our training instances have a median reference patch of $225$ changed lines across $5$ files.
Even this training subset has larger mean and median reference-patch sizes than the reported values for prior datasets in both changed lines and files.
In addition, our training trajectories have the second-highest reported mean and median token counts, at $91.7$k and $90.2$k, after MindForge.

\begin{table}[htbp]
\centering
\small
\setlength{\tabcolsep}{3pt}
\renewcommand{\arraystretch}{1.1}
\caption{Dataset scale and coverage. Our row reports verified tasks. $-$ denotes unreported or inapplicable values.}
\label{tab:dataset-comparison}
\begin{tabular}{lllrrr}
\toprule
Dataset & Task type & Method & Lang. & Repos & Tasks \\
\midrule
SWE-Gym~\cite{pan2025swegym} & Issue resolution & SFT & $1$ & $11$ & $2{,}438$ \\
SWE-smith~\cite{yang2025swesmith} & Issue resolution & SFT & $1$ & $128$ & $50{,}137$ \\
SWE-Mirror~\cite{wang2025swemirror} & Issue resolution & SFT & $4$ & $40$ & $60{,}671$ \\
SWE-rebench V2~\cite{badertdinov2026swerebenchv2} & Issue resolution & $-$ & $20$ & $3{,}617$ & $32{,}079$ \\
Scale-SWE~\cite{zhao2026scaleswe} & Issue resolution & SFT & $1$ & $5.2$k & $100$k \\
SWE-Stream~\cite{liu2026swestream} & Issue resolution & SFT & $6$ & $10{,}728$ & $80{,}874$ \\
SWE-Crafter~\cite{liu2026swecrafter} & Issue resolution & SFT & $10$ & $9{,}296$ & $50{,}926$ \\
TerminalHorizon~\cite{zou2026terminalhorizon} & Terminal tasks & SFT & $-$ & $-$ & $1{,}535$ \\
CalibForge~\cite{meng2026calibforge} & Terminal tasks & SFT\,+\,RL & $-$ & $-$ & $5{,}431$ \\
TMax~\cite{ivison2026tmax} & Terminal tasks & RL & $-$ & $-$ & $13{,}565$ \\
MindForge~\cite{chen2026mindforge} & Program synthesis & SFT & $15$ & $1{,}002$ & $1{,}002$ \\
SWE-Dev~\cite{du2025swedev} & Feature implementation & SFT\,+\,RL & $1$ & $1{,}033$ & $14{,}000$ \\
CodeMidas~\cite{ye2026codemidas} & Feature implementation & RL & $23$ & $3{,}185$ & $5{,}545$ \\
\midrule
\methodname & Feature implementation & SFT & $\mathbf{10}$ & $\mathbf{6{,}062}$ & $\mathbf{45{,}262}$ \\
\bottomrule
\end{tabular}
\end{table}

\begin{table}[htbp]
\centering
\small
\setlength{\tabcolsep}{3pt}
\renewcommand{\arraystretch}{1.1}
\caption{Reported reference-patch sizes (a) and training trajectory lengths (b). \emph{Verified} denotes validated tasks and \emph{Training} denotes tasks used for training. SWE-smith token median is the value measured by SWE-Crafter. $-$ denotes unreported or inapplicable values.}
\label{tab:task-scale}
\vspace{2pt}
\resizebox{\linewidth}{!}{%
\begin{tabular}[t]{@{}c@{}}
(a) Reference patch sizes \\
\begin{tabular}[t]{llcccc}
\toprule
\multirow{2}{*}{Dataset} & \multirow{2}{*}{Task set} & \multicolumn{2}{c}{Lines} & \multicolumn{2}{c}{Files} \\
\cmidrule(lr){3-4}\cmidrule(lr){5-6}
 & & Mean & Median & Mean & Median \\
\midrule
SWE-Gym & Verified & $69.8$ & $-$ & $2.5$ & $-$ \\
SWE-smith & Verified & $-$ & $5$ & $-$ & $-$ \\
Scale-SWE & Verified & $312.7$ & $63$ & $6.4$ & $3$ \\
SWE-rebench V2 & Verified & $-$ & $34$ & $-$ & $3$ \\
SWE-Stream & Verified & $87.2$ & $49$ & $3.6$ & $3$ \\
SWE-Dev & Training & $199.9$ & $-$ & $3$ & $-$ \\
CodeMidas & Training & $-$ & $142$ & $-$ & $-$ \\
SWE-Crafter & Verified & $168.8$ & $30$ & $4.3$ & $2$ \\
\midrule
\multirow{2}{*}{\methodname} & Verified & $\mathbf{854.4}$ & $\mathbf{400}$ & $\mathbf{10.4}$ & $\mathbf{7}$ \\
& Training & $\mathbf{463.5}$ & $\mathbf{225}$ & $\mathbf{7.8}$ & $\mathbf{5}$ \\
\bottomrule
\end{tabular}
\end{tabular}%
\hspace{1.2em}%
\begin{tabular}[t]{@{}c@{}}
(b) Trajectory lengths \\
\begin{tabular}[t]{lrcccc}
\toprule
\multirow{2}{*}{Dataset} & \multirow{2}{*}{Trajectories} & \multicolumn{2}{c}{Turns} & \multicolumn{2}{c}{Tokens} \\
\cmidrule(lr){3-4}\cmidrule(lr){5-6}
 & & Mean & Median & Mean & Median \\
\midrule
SWE-Gym & $491$ & $19$ & $-$ & $19$k & $-$ \\
SWE-smith & $5{,}016$ & $29$ & $-$ & $-$ & $34.4$k \\
Scale-SWE & $71{,}498$ & $-$ & $-$ & $49$k & $-$ \\
SWE-Stream & $118{,}688$ & $43.3$ & $-$ & $53.9$k & $-$ \\
SWE-Crafter & $68{,}851$ & $-$ & $60$ & $-$ & $43.9$k \\
MindForge & $1{,}001$ & $181.6$ & $176$ & $177$k & $182$k \\
\midrule
\methodname & $25{,}422$ & $41.2$ & $39$ & $91.7$k & $90.2$k \\
\bottomrule
\end{tabular}
\end{tabular}
}
\end{table}

\clearpage
\section{Additional Dataset Statistics}
\label{app:statistics}

Table~\ref{tab:construction-funnel} summarizes the construction pipeline.
Time and resource constraints left some candidates unprocessed at each stage.
Counts are deduplicated across retries, and completed counts include failures and timeouts.
Acceptance rates are calculated as accepted counts divided by completed counts.
Teacher-rollout completion counts come from archived Claude Code records, and retained training instances yield training trajectories after splitting compacted rollouts.
Tables~\ref{tab:training-languages} and~\ref{tab:training-patch-details} report language coverage and reference-patch sizes for verified and training tasks, with patch statistics restricted to source code.

\begingroup
\setlength{\intextsep}{8pt}
\begin{table}[ht]
\centering
\small
\caption{Construction and training-data statistics.}
\label{tab:construction-funnel}
\setlength{\tabcolsep}{4pt}
\begin{tabular}{llrrrr}
\toprule
Stage & Unit & Candidates & Completed & Accepted & Acceptance rate \\
\midrule
Extraction & Transition & $25{,}946$ & $15{,}097$ & $15{,}066$ & $99.79\%$ \\
Matching & Transition & $15{,}066$ & $15{,}059$ & $15{,}059$ & $100.00\%$ \\
Environment construction & Transition & $15{,}059$ & $14{,}044$ & $13{,}734$ & $97.79\%$ \\
Task synthesis & Feature change & $58{,}425$ & $51{,}899$ & $45{,}262$ & $87.21\%$ \\
Teacher rollout & Task & $45{,}262$ & $36{,}203$ & $19{,}461$ & $53.76\%$ \\
\bottomrule
\end{tabular}
\end{table}

\begin{table}[!htbp]
\centering
\small
\setlength{\tabcolsep}{2pt}
\renewcommand{\arraystretch}{1.08}
\caption{Language coverage of verified and training tasks, ordered by the verified-task count. Repository and transition counts are deduplicated within each language.}
\label{tab:training-languages}
\begin{tabular*}{\linewidth}{@{\extracolsep{\fill}}lrrrrrrrrrr@{}}
\toprule
\multirow{2}{*}{Language} & \multicolumn{2}{c}{Tasks} & \multicolumn{2}{c}{Repos} & \multicolumn{2}{c}{Transitions} & \multicolumn{2}{c}{Major} & \multicolumn{2}{c}{Minor} \\
\cmidrule(lr){2-3}\cmidrule(lr){4-5}\cmidrule(lr){6-7}\cmidrule(lr){8-9}\cmidrule(lr){10-11}
 & \multicolumn{1}{c}{Verified} & \multicolumn{1}{c}{Training} & \multicolumn{1}{c}{Verified} & \multicolumn{1}{c}{Training} & \multicolumn{1}{c}{Verified} & \multicolumn{1}{c}{Training} & \multicolumn{1}{c}{Verified} & \multicolumn{1}{c}{Training} & \multicolumn{1}{c}{Verified} & \multicolumn{1}{c}{Training} \\
\midrule
Python & $12{,}147$ & $4{,}582$ & $1{,}520$ & $1{,}179$ & $2{,}169$ & $1{,}561$ & $1{,}162$ & $845$ & $1{,}007$ & $716$ \\
TypeScript & $11{,}190$ & $4{,}370$ & $1{,}627$ & $1{,}254$ & $2{,}249$ & $1{,}603$ & $1{,}460$ & $1{,}052$ & $789$ & $551$ \\
Go & $6{,}349$ & $2{,}595$ & $878$ & $708$ & $1{,}293$ & $946$ & $605$ & $459$ & $688$ & $487$ \\
Rust & $6{,}199$ & $3{,}449$ & $695$ & $620$ & $993$ & $857$ & $341$ & $296$ & $652$ & $561$ \\
C++ & $2{,}505$ & $1{,}309$ & $300$ & $258$ & $464$ & $381$ & $214$ & $174$ & $250$ & $207$ \\
JavaScript & $2{,}375$ & $970$ & $388$ & $294$ & $513$ & $365$ & $372$ & $267$ & $141$ & $98$ \\
Java & $2{,}059$ & $963$ & $323$ & $264$ & $474$ & $359$ & $304$ & $238$ & $170$ & $121$ \\
C & $1{,}532$ & $838$ & $135$ & $124$ & $204$ & $182$ & $97$ & $90$ & $107$ & $92$ \\
PHP & $575$ & $253$ & $97$ & $76$ & $125$ & $92$ & $97$ & $72$ & $28$ & $20$ \\
Ruby & $331$ & $132$ & $99$ & $61$ & $120$ & $68$ & $102$ & $56$ & $18$ & $12$ \\
\midrule
Total & $45{,}262$ & $19{,}461$ & $6{,}062$ & $4{,}838$ & $8{,}604$ & $6{,}414$ & $4{,}754$ & $3{,}549$ & $3{,}850$ & $2{,}865$ \\
\bottomrule
\end{tabular*}
\end{table}

\begin{table}[!htbp]
\centering
\small
\setlength{\tabcolsep}{2pt}
\renewcommand{\arraystretch}{1.08}
\caption{Reference-patch statistics for verified and training tasks under the pipeline source scope. $\mathrm{Total}=\mathrm{Add}+\mathrm{Del}$. }
\label{tab:training-patch-details}
\begin{tabular*}{\linewidth}{@{\extracolsep{\fill}}lrrrrrrrr@{}}
\toprule
\multirow{2}{*}{Stat.} & \multicolumn{2}{c}{Files} & \multicolumn{2}{c}{Del.} & \multicolumn{2}{c}{Add} & \multicolumn{2}{c}{Total} \\
\cmidrule(lr){2-3}\cmidrule(lr){4-5}\cmidrule(lr){6-7}\cmidrule(lr){8-9}
 & \multicolumn{1}{c}{Verified} & \multicolumn{1}{c}{Training} & \multicolumn{1}{c}{Verified} & \multicolumn{1}{c}{Training} & \multicolumn{1}{c}{Verified} & \multicolumn{1}{c}{Training} & \multicolumn{1}{c}{Verified} & \multicolumn{1}{c}{Training} \\
\midrule
Mean & $10.4$ & $7.8$ & $141.5$ & $99.7$ & $712.9$ & $363.7$ & $854.4$ & $463.5$ \\
Std. & $15.6$ & $13.1$ & $759.1$ & $754.9$ & $1{,}369.0$ & $795.1$ & $1{,}860.1$ & $1{,}396.5$ \\
P25 & $4.0$ & $3.0$ & $3.0$ & $2.0$ & $141.0$ & $71.0$ & $176.0$ & $91.0$ \\
P50 & $7.0$ & $5.0$ & $18.0$ & $13.0$ & $342.0$ & $188.0$ & $400.0$ & $225.0$ \\
P75 & $12.0$ & $9.0$ & $75.0$ & $51.0$ & $773.0$ & $390.0$ & $888.0$ & $465.0$ \\
P95 & $30.0$ & $22.0$ & $525.0$ & $325.0$ & $2{,}553.0$ & $1{,}180.0$ & $2{,}970.0$ & $1{,}418.0$ \\
\bottomrule
\end{tabular*}
\end{table}

\clearpage
\section{Training Details and Learning Curves}
\label{app:training}

Table~\ref{tab:training-config} summarizes the training configuration.
All three models complete $3$ epochs in $3{,}390$ steps, and we evaluate the final checkpoint.

\paragraph{Training dynamics.}
Figure~\ref{fig:training-loss} shows decreasing training loss for all three models.
Qwen3.8-27B starts with a lower loss, while Qwen3.6-27B achieves a larger reduction and approaches it by the end of training.
Comparing the first and last $100$ steps, the gap between their mean losses shrinks from $0.105$ to $0.010$, with final-window means of $0.445$ for Qwen3.6-27B and $0.434$ for Qwen3.8-27B.
This suggests that the stronger backbone initially fits the training trajectories better, leaving more scope for Qwen3.6-27B to benefit from this supervision.
The narrowing loss gap is consistent with the larger DeepSWE gain of Qwen3.6-27B ($+20.0$\pp \versus $+4.1$\pp) and its performance exceeding the base Qwen3.8-27B on all three benchmarks in Table~\ref{tab:results}.

\begin{table}[ht]
\centering
\small
\setlength{\tabcolsep}{6pt}
\renewcommand{\arraystretch}{1.08}
\caption{Shared SFT configuration for the three models.}
\label{tab:training-config}
\begin{tabular}{ll}
\toprule
Parameter & Value \\
\midrule
Epochs & $3$ \\
Optimizer steps & $3{,}390$ \\
Packed sequence length & $262{,}144$ \\
Global batch size & $8$ \\
Peak / minimum learning rate & $10^{-5}$ / $5\times10^{-7}$ \\
Learning-rate schedule & Cosine decay \\
Warmup fraction & $5\%$ \\
AdamW $\beta_1$, $\beta_2$ & $0.9$, $0.95$ \\
Weight decay & $0.1$ \\
Gradient clipping & $1.0$ \\
MTP layers & $1$ \\
MTP loss coefficient & $0.1$ \\
\bottomrule
\end{tabular}
\end{table}

\begin{figure}[ht]
\centering
\includegraphics[width=\linewidth]{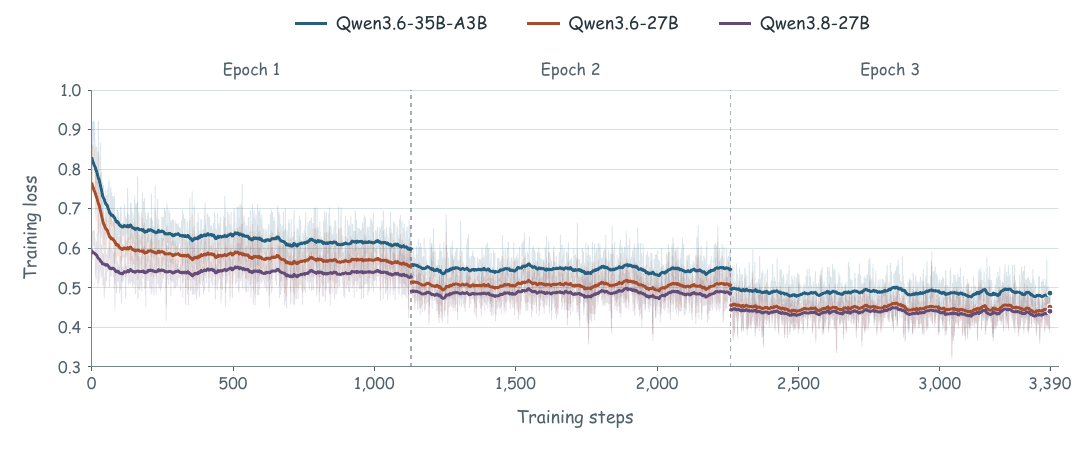}
\caption{Training loss of the three models over $3$ epochs. Faint lines show per-step values, and solid lines show a $51$-step moving average computed within each epoch. Dashed lines mark epoch boundaries.}
\label{fig:training-loss}
\end{figure}

\clearpage
\section{Benchmark Evaluation Configurations}
\label{app:benchmark-config}

\paragraph{Shared agent settings.}
The main evaluations use Claude Code $2.1.210$ with the evaluated model as its backend.
Model servers support contexts of up to $262{,}144$ tokens, and the agent's auto-compaction window is set to $170{,}000$ tokens.
We disable the \texttt{Agent}, \texttt{WebSearch}, and \texttt{WebFetch} tools.
Table~\ref{tab:benchmark-config} lists the task counts, container resources, and execution limits used for each benchmark.

\begin{table}[ht]
\centering
\small
\setlength{\tabcolsep}{5pt}
\caption{Configurations for the main benchmark evaluations. Resources are per task container, and time limits are in seconds. The NL2Repo-Bench test limit applies to each test command.}
\label{tab:benchmark-config}
\begin{tabular}{lccccc}
\toprule
\multirow{2}{*}{Benchmark} & \multirow{2}{*}{Tasks} & \multirow{2}{*}{CPUs} & \multirow{2}{*}{RAM (GiB)} & \multicolumn{2}{c}{Time limit (s)} \\
\cmidrule(lr){5-6}
 & & & & Agent & Tests \\
\midrule
DeepSWE v1.1 & $113$ & $8$ & $16$ & $10{,}800$ & $1{,}800$ \\
SWE-Bench Pro v2 & $642$ & $8$ & $32$ & $6{,}000$ & $3{,}000$ \\
Terminal-Bench 2.1 & $89$ & $16$ & $16$ & $21{,}600$ & $7{,}200$ \\
NL2Repo-Bench & $104$ & $8$ & $32$ & $10{,}800$ & $10{,}800$ \\
\bottomrule
\end{tabular}
\end{table}

\paragraph{DeepSWE v1.1.}
The solver agent implements the feature in the provided repository without network access.
We extract its submitted patch and evaluate it in a separate verifier container, also without network access.
Table~\ref{tab:deepswe-test-counts} reports the number of \texttt{F2P} and \texttt{P2P} tests per task.

\begin{table}[ht]
\centering
\small
\setlength{\tabcolsep}{5pt}
\caption{Per-task test counts of the $113$ DeepSWE v1.1 tasks.}
\label{tab:deepswe-test-counts}
\begin{tabular}{lrrrrrr}
\toprule
Tests & Min & P25 & P50 & P75 & Max & Mean \\
\midrule
\texttt{F2P} & $2$ & $22$ & $44$ & $78$ & $254$ & $52.0$ \\
\texttt{P2P} & $1$ & $29$ & $165$ & $979$ & $66{,}265$ & $2{,}047.4$ \\
\bottomrule
\end{tabular}
\end{table}

\paragraph{SWE-Bench Pro v2.}
We use the public v2 evaluation set with its benchmark images and tests.
The solver agent works without network access.
Its patch is applied to a clean evaluation container, where network access is enabled for grading.

\paragraph{Terminal-Bench 2.1.}
We use the benchmark's task environments and test scripts with Harbor-style network settings\footnote{\url{https://docs.harborframework.com/tasks/network-policies}}.
During solver agent execution, outbound access is restricted to a shared allowlist of package sources and additional hosts required by individual tasks.
Network access is reopened for grading, which runs in the same task container.

\paragraph{NL2Repo-Bench.}
The solver agent builds a repository from scratch based on the requirements and preinstalled dependencies.
We remove reference implementations and cached copies from the environment and disable network access.
We also use a private mount namespace to hide runtime directories that may contain reference code and drop mount privileges to prevent restoring access.
The submitted repository is evaluated in a fresh container using the benchmark's hidden tests, with network access enabled for dependency installation during grading.
We count only hidden-test outcomes against the declared test total for each repository and average the resulting fractions across repositories.

\clearpage
\section{Sources of Reported Benchmark Results}
\label{app:score-sources}

\paragraph{Qwen baselines.}
For Qwen3.6-27B and Qwen3.8-27B, the DeepSWE v1.1, Terminal-Bench 2.1, and NL2Repo-Bench baselines come from the Qwen3.8-27B model card~\cite{qwen2026qwen38card}.
For Qwen3.6-35B-A3B, we use the Ornith-1.5 report for DeepSWE and Terminal-Bench~\cite{ornith2026v1535bcard}, and its own model card for NL2Repo-Bench~\cite{qwen2026qwen3635bcard}.
The SWE-Bench Pro v2 baselines come from the Logics-SWE model cards for the two Qwen3.6 models~\cite{logics2026swe35b,logics2026swe27b}, and the full-set base-agent results in SatisFix for Qwen3.8-27B~\cite{wang2026satisfix}.

\paragraph{Other reported models.}
Table~\ref{tab:score-sources} lists the sources of the other reported results in Tables~\ref{tab:results} and~\ref{tab:transfer-results}.

\begin{table}[htbp]
\centering
\small
\setlength{\tabcolsep}{6pt}
\renewcommand{\arraystretch}{1.1}
\caption{Sources of reported baseline scores in Tables~\ref{tab:results} and~\ref{tab:transfer-results}.}
\label{tab:score-sources}
\begin{tabular}{ll}
\toprule
Model / Method & Source \\
\midrule
Frontier models, SWE-Bench Pro v2 & Paper and leaderboard~\cite{dan2026swebenchprov2,scaleai2026swebenchprov2leaderboard} \\
Gemini 3.8 Flash & Model card~\cite{google2026gemini38flash} \\
Claude Opus 5 / GPT-5.6 Sol & Model cards~\cite{deepseekai2026v41flash,deepseekai2026v41flash1017} \\
Kimi K3 & Model cards~\cite{moonshot2026kimik3,deepseekai2026v41flash1017} \\
Qwen3.8-Max & Model card~\cite{qwen2026qwen38maxcard} \\
LongCat-2.5 & Model card~\cite{meituan2026longcat25} \\
GLM-5.3 & Model card~\cite{zai2026glm53} \\
DeepSeek-V4.1-Flash-1017 & Model cards~\cite{deepseekai2026v41flash1017,nvidia2026deepseek1017} \\
MiniMax-M3.1-Flash & Model card~\cite{minimax2026m31flash} \\
Beam 1.0 & Model cards~\cite{reflection2026beam,ornith2026v15122bcard} \\
Sage S2.1 Flash & Model card~\cite{internlm2026sage21flash} \\
CodeMidas & Paper~\cite{ye2026codemidas} \\
Laguna S 2.1 & Model card~\cite{poolside2026lagunas21} \\
Ornith-1.0 / 1.5 (35B-A3B) & Model card~\cite{ornith2026v1535bcard} \\
Nanbeige4.3-33B & Model card~\cite{nanbeige2026nanbeige43} \\
DaisyRose-27B & Model card~\cite{radixark2026daisyrose} \\
MindForge-27B & Paper~\cite{chen2026mindforge} \\
TerminalHorizon-27B & Paper~\cite{zou2026terminalhorizon} \\
Terminal-Universe-27B & Paper~\cite{wu2026terminaluniverse} \\
CalibForge-35B-A3B & Paper~\cite{meng2026calibforge} \\
RepoHorizen-35B-A3B & Paper~\cite{tian2026repofactory} \\
\bottomrule
\end{tabular}
\end{table}

\clearpage
\section{Data Construction Prompts}
\label{app:prompts}
\newcommand{\promptarg}[1]{\textcolor{blue}{\{#1\}}}

We provide the task prompts for change extraction, file-level matching, environment construction, and task synthesis.
Blue text denotes instance-specific inputs or configurable values supplied by the harness.
The prompt text is retained with its Markdown notation.
Gray italic notes identify conditional blocks and are not part of the prompts.
Build initialization variants are listed separately to avoid repeating their shared instructions.
\subsection{Change Extraction}
\label{app:prompts:extract}
Prompt~\ref{prompt:extract-task} extracts individual changes and their supporting repository context.

\begingroup
\captionsetup{hypcap=false}
\begin{AIBox}[breakable,lines before break=5,
  title after break={Change Extraction: Task Prompt (cont.)}]{Change Extraction: Task Prompt}
\ttfamily\scriptsize\raggedright
\setlength{\parindent}{0pt}
\# Extract the changes of \promptarg{repository}
\par\vspace{0.55em}
Inputs: \textasciigrave{}note.md\textasciigrave{} (the release notes) and \textasciigrave{}codebase/\textasciigrave{} (version B with its git history).
\par\vspace{0.55em}
\#\# Version context\\*[0pt]
- A: \textasciigrave{}\promptarg{from\_revision}\textasciigrave{}\\[0pt]
- B: \textasciigrave{}\promptarg{revision}\textasciigrave{}
\par\vspace{0.55em}
\#\# Output\\*[0pt]
Write \textasciigrave{}changes.jsonl\textasciigrave{} in this workspace, one JSON object per line, fields in this order:\\[0pt]
\textasciigrave{}\textasciigrave{}\textasciigrave{}json\\*[0pt]
\{"id": "change\_1", "original": "verbatim passage from note.md", "extend": "what changed, from inspected evidence", "github": ["1234"], "type": ["feature"]\}\\[0pt]
\textasciigrave{}\textasciigrave{}\textasciigrave{}\\*[0pt]
\textasciigrave{}id\textasciigrave{} runs \textasciigrave{}change\_1\textasciigrave{}, \textasciigrave{}change\_2\textasciigrave{}, ... Before finishing, parse every line as JSON and check the five fields.\\[0pt]
Close your final message with the newly discovered IDs, their commit SHAs and the item each belongs to.
\par\noindent\begin{minipage}{\linewidth}\ttfamily\scriptsize\raggedright
\par\medskip\hrule\medskip
{\normalfont\itshape\color{black!60}For a shallow clone, insert this line after the version context.\par}\nopagebreak[4]\smallskip\nopagebreak[4]
- The clone is shallow. Missing history is not evidence: state the uncertainty in \textasciigrave{}extend\textasciigrave{} instead of guessing.
\end{minipage}\par
\par\noindent\begin{minipage}{\linewidth}\ttfamily\scriptsize\raggedright
\par\medskip\hrule\medskip
{\normalfont\itshape\color{black!60}After validation fails, append this block and repeat the error row for each reported error.\par}\nopagebreak[4]\smallskip\nopagebreak[4]
\#\# Correct the previous output\\*[0pt]
The harness rejected \textasciigrave{}changes.jsonl\textasciigrave{}:\\[0pt]
- \promptarg{validation\_error}\\[0pt]
Fix these entries in the existing file and keep the valid ones. Recheck JSON, sequential IDs, the five fields and that every GitHub reference is reachable.
\end{minipage}\par
\end{AIBox}
\nopagebreak[4]
\captionof{prompt}{Change extraction prompt with an optional history warning and validation feedback.}
\label{prompt:extract-task}
\endgroup
\medskip

\subsection{File-Level Matching}
\label{app:prompts:match}
Prompt~\ref{prompt:match-task} assigns each changed file to one or more changes or marks it as \texttt{unmatched}.

\begingroup
\captionsetup{hypcap=false}
\begin{AIBox}[breakable,lines before break=5,
  title after break={File-Level Matching: Task Prompt (cont.)}]{File-Level Matching: Task Prompt}
\ttfamily\scriptsize\raggedright
\setlength{\parindent}{0pt}
\# Match this batch of changed files
\par\vspace{0.55em}
Inputs: \textasciigrave{}changes.jsonl\textasciigrave{}, \textasciigrave{}changes.diff\textasciigrave{}, \textasciigrave{}codebase/\textasciigrave{}.
\par\vspace{0.55em}
\#\# Version context\\*[0pt]
- A: \textasciigrave{}\promptarg{from\_sha}\textasciigrave{}\\[0pt]
- B: \textasciigrave{}\promptarg{to\_sha}\textasciigrave{}
\par\vspace{0.55em}
\#\# Output\\*[0pt]
Write \textasciigrave{}matching.jsonl\textasciigrave{}, one JSON object per line:\\[0pt]
\textasciigrave{}\textasciigrave{}\textasciigrave{}jsonl\\*[0pt]
\{"id":"change\_1","files":["src/a.py","src/b.py"]\}\\[0pt]
\{"id":"change\_2","files":["src/b.py","tests/test\_b.py"]\}\\[0pt]
\{"id":"unmatched","files":["src/other.py"]\}\\[0pt]
\textasciigrave{}\textasciigrave{}\textasciigrave{}\\*[0pt]
Allowed paths for this batch (JSON): \promptarg{allowed\_files\_json}
\par\vspace{0.55em}
Before finishing, parse every line with \textasciigrave{}json.loads\textasciigrave{} and check the IDs, the exact allowed paths, duplicates, that every allowed path is covered, and that no path is both matched and unmatched.
\par\noindent\begin{minipage}{\linewidth}\ttfamily\scriptsize\raggedright
\par\medskip\hrule\medskip
{\normalfont\itshape\color{black!60}After validation fails, append this block.\par}\nopagebreak[4]\smallskip\nopagebreak[4]
\#\# Correct the previous attempt\\*[0pt]
The harness rejected the previous output: \promptarg{validation\_error}\\[0pt]
If \textasciigrave{}matching.jsonl\textasciigrave{} exists here it is that invalid output. Correct it from the original inputs, then validate it again.
\end{minipage}\par
\end{AIBox}
\nopagebreak[4]
\captionof{prompt}{File-level matching prompt with validation feedback.}
\label{prompt:match-task}
\endgroup
\medskip

\subsection{Environment Construction}
\label{app:prompts:build}
Prompt~\ref{prompt:build-task} asks the agent to prepare a dependency-only environment for release $B$, together with scripts for rebuilding the project offline and running transition-related tests.
Prompt~\ref{prompt:build-variants} provides alternative starting points for reusing, converting, or repairing an existing environment.
All variants share the same verification and output requirements.

\begingroup
\captionsetup{hypcap=false}
\begin{AIBox}[breakable,lines before break=5,
  title after break={Environment Construction: Task Prompt (cont.)}]{Environment Construction: Task Prompt}
\ttfamily\scriptsize\raggedright
\setlength{\parindent}{0pt}
\# Build the environment of \promptarg{repository} at \promptarg{to\_version}
\par\vspace{0.55em}
- Repository: https://github.com/\promptarg{repository}\\[0pt]
- Version B: \textasciigrave{}\promptarg{to\_tag}\textasciigrave{}, commit \textasciigrave{}\promptarg{to\_sha}\textasciigrave{} (\promptarg{to\_date}). Version A was \textasciigrave{}\promptarg{from\_tag}\textasciigrave{}.\\[0pt]
- Inputs: \textasciigrave{}codebase/\textasciigrave{} (checkout of B), \textasciigrave{}changes.jsonl\textasciigrave{} (what this transition changed), \textasciigrave{}test\_files.txt\textasciigrave{}, \textasciigrave{}check.sh\textasciigrave{} (the final check), \textasciigrave{}run\_tests.sh\textasciigrave{} (template).
\par\vspace{0.55em}
\#\# Starting point\\*[0pt]
No earlier environment exists for this repository. Read the docs, build manifests and CI configuration in \textasciigrave{}codebase/\textasciigrave{} to identify the toolchain, dependencies, required services and the test command. Write a runnable Dockerfile, then build.
\par\vspace{0.55em}
\#\# Test files\\*[0pt]
\textasciigrave{}test\_files.txt\textasciigrave{} lists every test file this version transition touched (from the A..B diff) that exists at B. The environment must be able to run them. If a change in \textasciigrave{}changes.jsonl\textasciigrave{} has no test in the list, you may add existing test files that cover it, one repository-relative path per line; keep additions few. The list holds at most \promptarg{max\_test\_files} paths.
\par\vspace{0.55em}
\#\# run\_tests.sh and rebuild.sh\\*[0pt]
\textasciigrave{}run\_tests.sh\textasciigrave{} is a template: fill in \textasciigrave{}run\_one\textasciigrave{}, which runs the tests of one file and returns their exit code. Keep the loop and its \textasciigrave{}CHAIN\_TEST <path> EXIT <code>\textasciigrave{} lines unchanged. When the framework's smallest unit is larger than a file (a Go package, a Rust crate or test target), run the unit that contains the file.\\[0pt]
\textasciigrave{}rebuild.sh\textasciigrave{} builds the project from the source in \textasciigrave{}/testbed\textasciigrave{} as it is: everything the tests need beyond the source itself (compile, bundle, generate, reinstall). It runs without network, both on a fresh container of your image, which holds no build output, and again after the source is edited. Leave only the shebang when the tests run straight from the source.\\[0pt]
Both scripts are run by the harness inside a container of your image, as the final check below does, with \textasciigrave{}/testbed\textasciigrave{} as the working directory; they never run on the host. Neither may call \textasciigrave{}docker\textasciigrave{}: a rebuild written as \textasciigrave{}docker exec\textasciigrave{} into your test container works once for you and fails for everyone after you.
\par\vspace{0.55em}
\#\# Build and final check\\*[0pt]
\textasciigrave{}\textasciigrave{}\textasciigrave{}bash\\*[0pt]
docker build {-}{-}platform=\promptarg{docker\_platform} -t \promptarg{image\_tag} - < Dockerfile\\[0pt]
\textasciigrave{}\textasciigrave{}\textasciigrave{}\\*[0pt]
After the last build, run the final check from the workspace: \textasciigrave{}bash check.sh\textasciigrave{}. Do not edit it. It runs \textasciigrave{}rebuild.sh\textasciigrave{} in a fresh container of your image without network, as the solver builds, commits that container, and runs \textasciigrave{}run\_tests.sh\textasciigrave{} on every listed file in a container of the result with the network, as the verifier grades; it writes \textasciigrave{}rebuild\_logs.txt\textasciigrave{} and \textasciigrave{}test\_logs.txt\textasciigrave{}. When it or any other long command runs in the background, check its log every minute or two and go on as soon as it finishes; never sleep for a long fixed time.
\par\vspace{0.55em}
\textasciigrave{}rebuild.sh\textasciigrave{} must exit 0 without network, and every listed file must produce its \textasciigrave{}CHAIN\_TEST\textasciigrave{} line. A file may fail only for a cause outside the environment: it calls a live external service (a public API or website, a cloud endpoint, a chain node), targets another platform, or fails upstream at B. A file that downloads something while it runs (a model, a dataset, a fixture, a package, a browser) has no such cause, even when it passes here: download that in the Dockerfile. Import errors, collection errors and build errors mean the environment is not finished.
\par\vspace{0.55em}
\#\# status.json\\*[0pt]
\textasciigrave{}\textasciigrave{}\textasciigrave{}json\\*[0pt]
\{"finished": true, "tests\_run": 12, "tests\_passed": 11, "failed": \{"tests/test\_s3.py": "needs a real S3 endpoint"\}, "reason": ""\}\\[0pt]
\textasciigrave{}\textasciigrave{}\textasciigrave{}\\*[0pt]
\textasciigrave{}tests\_run\textasciigrave{} counts the \textasciigrave{}CHAIN\_TEST\textasciigrave{} lines of \textasciigrave{}test\_logs.txt\textasciigrave{}, \textasciigrave{}tests\_passed\textasciigrave{} those with \textasciigrave{}EXIT 0\textasciigrave{}; \textasciigrave{}failed\textasciigrave{} names every other file with its cause. When you stop without a working environment, write \textasciigrave{}"finished": false\textasciigrave{} and the blocker in \textasciigrave{}reason\textasciigrave{}.
\par\vspace{0.55em}
Keep the image \textasciigrave{}\promptarg{image\_tag}\textasciigrave{} you validated last. The harness runs the same check on exactly that image and records its own results; it also inspects the image and rejects build output or a copy of the project left in it. Then it archives the image and removes it.
\par\noindent\begin{minipage}{\linewidth}\ttfamily\scriptsize\raggedright
\par\medskip\hrule\medskip
{\normalfont\itshape\color{black!60}If the test list is empty, insert this sentence after the first sentence under Test files.\par}\nopagebreak[4]\smallskip\nopagebreak[4]
Here the list starts empty: fill it with existing test files that exercise the source changed in \textasciigrave{}changes.jsonl\textasciigrave{}.
\end{minipage}\par
\par\noindent\begin{minipage}{\linewidth}\ttfamily\scriptsize\raggedright
\par\medskip\hrule\medskip
{\normalfont\itshape\color{black!60}After validation fails, append this block.\par}\nopagebreak[4]\smallskip\nopagebreak[4]
\#\# Correct the previous attempt\\*[0pt]
The harness rejected the delivery: \promptarg{validation\_error}\\[0pt]
The files of that attempt are still here. Fix the cause, rerun the final check when the image or the scripts changed, and update \textasciigrave{}status.json\textasciigrave{}.
\end{minipage}\par
\end{AIBox}
\nopagebreak[4]
\captionof{prompt}{Environment construction prompt when no reference environment is available.}
\label{prompt:build-task}
\endgroup
\medskip

\begingroup
\captionsetup{hypcap=false}
\begin{AIBox}[breakable,lines before break=5,
  title after break={Environment Construction: Initialization Variants (cont.)}]{Environment Construction: Initialization Variants}
\ttfamily\scriptsize\raggedright
\setlength{\parindent}{0pt}
\par\noindent\begin{minipage}{\linewidth}\ttfamily\scriptsize\raggedright
{\normalfont\itshape\color{black!60}For a reused reference environment, replace the Inputs line with the following.\par}\nopagebreak[4]\smallskip\nopagebreak[4]
- Inputs: \textasciigrave{}codebase/\textasciigrave{} (checkout of B), \textasciigrave{}changes.jsonl\textasciigrave{} (what this transition changed), \textasciigrave{}test\_files.txt\textasciigrave{}, \textasciigrave{}check.sh\textasciigrave{} (the final check), \textasciigrave{}run\_tests.sh\textasciigrave{} (template), \textasciigrave{}reference.Dockerfile\textasciigrave{}.
\end{minipage}\par
\par\noindent\begin{minipage}{\linewidth}\ttfamily\scriptsize\raggedright
\par\medskip\hrule\medskip
{\normalfont\itshape\color{black!60}When reusing an environment from this pipeline, replace Starting point with this block.\par}\nopagebreak[4]\smallskip\nopagebreak[4]
\#\# Starting point\\*[0pt]
\textasciigrave{}reference.Dockerfile\textasciigrave{} built this repository at version \promptarg{reference\_version} (\promptarg{reference\_date}) under this same contract and passed its final check. Point it at B, build, and run the final check. Change anything else only when the repository at B or an actual error requires it.
\end{minipage}\par
\par\noindent\begin{minipage}{\linewidth}\ttfamily\scriptsize\raggedright
\par\medskip\hrule\medskip
{\normalfont\itshape\color{black!60}When reusing an environment from the issue-based pipeline, replace Starting point with this block.\par}\nopagebreak[4]\smallskip\nopagebreak[4]
\#\# Starting point\\*[0pt]
\textasciigrave{}reference.Dockerfile\textasciigrave{} built this repository at another commit (the one it checks out) for another pipeline and was verified there. Same base image and \textasciigrave{}/testbed\textasciigrave{} layout. Its system packages and toolchain are usually still right; dependencies and the project build follow B's own manifests. Drop its final \textasciigrave{}history-seal\textasciigrave{} RUN. Adapt it to B and build promptly; the test scripts are yours to write.
\end{minipage}\par
\par\noindent\begin{minipage}{\linewidth}\ttfamily\scriptsize\raggedright
\par\medskip\hrule\medskip
{\normalfont\itshape\color{black!60}For an existing environment of the same transition, replace the Inputs line with the following.\par}\nopagebreak[4]\smallskip\nopagebreak[4]
- Inputs: \textasciigrave{}codebase/\textasciigrave{} (checkout of B), \textasciigrave{}changes.jsonl\textasciigrave{} (what this transition changed), \textasciigrave{}test\_files.txt\textasciigrave{}, \textasciigrave{}check.sh\textasciigrave{} (the final check), \textasciigrave{}Dockerfile\textasciigrave{}, \textasciigrave{}rebuild.sh\textasciigrave{}, \textasciigrave{}run\_tests.sh\textasciigrave{} (this environment's current build, to edit), \textasciigrave{}previous\_results.txt\textasciigrave{} (its final check).
\end{minipage}\par
\par\medskip\hrule\medskip
{\normalfont\itshape\color{black!60}For conversion to a dependency-only environment, replace Starting point with this block.\par}\nopagebreak[4]\smallskip\nopagebreak[4]
\#\# Starting point\\*[0pt]
This environment already has a working build, made under an earlier contract that let the Dockerfile build and install the project; most builds did. Its files are in this workspace: \textasciigrave{}Dockerfile\textasciigrave{}, \textasciigrave{}rebuild.sh\textasciigrave{}, \textasciigrave{}run\_tests.sh\textasciigrave{} and \textasciigrave{}test\_files.txt\textasciigrave{}, and \textasciigrave{}previous\_results.txt\textasciigrave{} holds its final check (\textasciigrave{}<file> EXIT <code>\textasciigrave{}; \promptarg{previous\_passed} of \promptarg{previous\_run} files passed). Edit these files in place to bring the build to the current contract: take the project build out of the \textasciigrave{}Dockerfile\textasciigrave{}, download there whatever building and testing need without network, and make \textasciigrave{}rebuild.sh\textasciigrave{} build the project. Keep the toolchain, the dependency versions, \textasciigrave{}run\_tests.sh\textasciigrave{} and the test list unless the contract requires a change; the list may grow but keeps every file it has. A file that passed before must pass again unless it calls a live external service; name each such file and its cause in \textasciigrave{}failed\textasciigrave{}.
\par\medskip\hrule\medskip
{\normalfont\itshape\color{black!60}When repairing an existing dependency-only environment, use this starting point. Include the sentence about previously passing tests only when applicable.\par}\nopagebreak[4]\smallskip\nopagebreak[4]
\#\# Starting point\\*[0pt]
This environment already has a build under the current contract, migrated from an earlier one. Its files are in this workspace: \textasciigrave{}Dockerfile\textasciigrave{}, \textasciigrave{}rebuild.sh\textasciigrave{}, \textasciigrave{}run\_tests.sh\textasciigrave{} and \textasciigrave{}test\_files.txt\textasciigrave{}, and \textasciigrave{}previous\_results.txt\textasciigrave{} holds each file's best earlier result, from this build's final check or the build it was migrated from (\textasciigrave{}<file> EXIT <code>\textasciigrave{}; \promptarg{previous\_passed} of \promptarg{previous\_run} files passed). These files passed before the migration and fail in this build: \promptarg{previously\_passing\_files}. Edit these files in place so that the final check passes: \textasciigrave{}rebuild.sh\textasciigrave{} builds the project without network and every file of the list reports its result. Keep the toolchain, the dependency versions, \textasciigrave{}run\_tests.sh\textasciigrave{} and the test list unless a fix requires a change; the list may grow but keeps every file it has. A file that passed before must pass again unless it calls a live external service; name each such file and its cause in \textasciigrave{}failed\textasciigrave{}.
\end{AIBox}
\nopagebreak[4]
\captionof{prompt}{Initialization blocks for reusing, converting, or repairing an existing environment.}
\label{prompt:build-variants}
\endgroup
\medskip

\clearpage
\subsection{Task Synthesis}
\label{app:prompts:synth}
Prompt~\ref{prompt:synth-task} asks the agent to mask a selected feature, write its instruction and hidden tests, and verify both the masked and restored implementations.
The extended description and matched test-file list are included when available.
References to rules~4 and~6 concern task instruction requirements and cleanup of reference-code copies, respectively.

\begingroup
\captionsetup{hypcap=false}
\begin{AIBox}[breakable,lines before break=5,
  title after break={Task Synthesis: Task Prompt (cont.)}]{Task Synthesis: Task Prompt}
\ttfamily\scriptsize\raggedright
\setlength{\parindent}{0pt}
\# Make a task from one change of \promptarg{repository} \promptarg{from\_tag} \ensuremath{\rightarrow} \promptarg{to\_tag}
\par\vspace{0.55em}
- Repository: https://github.com/\promptarg{repository}; version B is \textasciigrave{}\promptarg{to\_tag}\textasciigrave{}, commit \textasciigrave{}\promptarg{to\_sha}\textasciigrave{}.\\[0pt]
- The change: \promptarg{change\_original}\\[0pt]
- What the code shows: \promptarg{change\_extended\_description}\\[0pt]
- Its files, from file-level matching: \promptarg{matched\_source\_files}; tests: \promptarg{matched\_test\_files}.\\[0pt]
- \textasciigrave{}code.diff\textasciigrave{} and \textasciigrave{}test.diff\textasciigrave{}: the A..B diff of those files, source and tests apart; hunks of other changes are in them too.\\[0pt]
- The environment: built by an agent, which ran \promptarg{build\_run} test file(s) at B, \promptarg{build\_passed} passing. \textasciigrave{}reference/run\_tests.sh\textasciigrave{} and \textasciigrave{}reference/rebuild.sh\textasciigrave{} are what it used to run and rebuild; take from them what \textasciigrave{}test.sh\textasciigrave{} needs.
\par\vspace{0.55em}
\#\# Deliver
\par\vspace{0.55em}
1. **\textasciigrave{}codebase/\textasciigrave{}** with the change removed and the hidden tests added: new test files at the repository's test paths, \textasciigrave{}test.sh\textasciigrave{} at the repository root (\textasciigrave{}codebase/test.sh\textasciigrave{}, not the workspace). The harness cuts \textasciigrave{}mask.patch\textasciigrave{} (your edits and deletions of existing files) and \textasciigrave{}test.patch\textasciigrave{} (the files listed in \textasciigrave{}status.json\textasciigrave{}) from this tree; \textasciigrave{}solution.patch\textasciigrave{} is the mask reverted without the test files. A new test file that is not listed would stay in the solver's tree: list it or remove it.\\[0pt]
2. **\textasciigrave{}instruction.md\textasciigrave{}**: a short request as in rule 4. Before you finish, reread it as the solver: cut every sentence that says how to build it, but keep the compatibility requirements of the restored B tests, and make sure everything the hidden tests and the restored B tests rely on is there.\\[0pt]
3. **\textasciigrave{}setup.sh\textasciigrave{}** when the environment needs it; leave it as delivered otherwise.\\[0pt]
4. **\textasciigrave{}clean.txt\textasciigrave{}**: the copies of the change's code to delete from the environment (rule 6); leave it as delivered when G3 finds nothing or none of its findings is a leak.\\[0pt]
5. **\textasciigrave{}status.json\textasciigrave{}**: \textasciigrave{}\{"finished": true, "reason": "", "tests": ["tests/test\_<feature>.py", "test.sh"], "coverage": [\{"behaviour": "<a core behaviour of the change>", "tests": ["<full test ids from the report>"], "reason": ""\}]\}\textasciigrave{}. \textasciigrave{}tests\textasciigrave{} lists every new test file and fixture, plus \textasciigrave{}test.sh\textasciigrave{}. \textasciigrave{}coverage\textasciigrave{} maps each core behaviour of the original change to the fail-to-pass ids that check it, hidden or restored, as the report under \textasciigrave{}check/\textasciigrave{} names them; it is for reviewers, not the solver, and the harness checks it: a behaviour that cites tests cites at least one fail-to-pass id, and every cited id is graded. A core behaviour that is not removed by the mask or not checked by a fail-to-pass id is a blocker: write \textasciigrave{}finished: false\textasciigrave{} with the reason. An implementation detail left untested is fine; say why in that entry's \textasciigrave{}reason\textasciigrave{}. \textasciigrave{}finished: false\textasciigrave{} with the blocker in \textasciigrave{}reason\textasciigrave{} whenever you stop short.
\par\vspace{0.55em}
\#\# Check
\par\vspace{0.55em}
\textasciigrave{}bash check.sh\textasciigrave{} cuts the patches and replays in a fresh container of the B image, as the harness does again after you:
\par\vspace{0.55em}
- **G1 environment**: \textasciigrave{}setup.sh\textasciigrave{} (exit 0, tracked files untouched, \textasciigrave{}python3\textasciigrave{} present), then the deletions of \textasciigrave{}clean.txt\textasciigrave{}.\\[0pt]
- **G2 mask**: \textasciigrave{}mask.patch\textasciigrave{} applies and the masked project builds; \textasciigrave{}test.patch\textasciigrave{} (your hidden tests and \textasciigrave{}test.sh\textasciigrave{}) applies; the existing tests that passed at B and that your mask left alone all pass (one that fails is a test of the task left unmasked, or a broken mask).\\[0pt]
- **G3 leak**: the environment, as the task image holds it, is scanned for the code your mask removes: installed packages, package caches, other checkouts, and tracked files your mask left alone. It compares every removed line, short ones included, and every file your mask changes as a whole. A finding is a byte-identical copy of a file your mask changes, a file holding 1,000 or more characters of one masked file's removed code in one stretch, or at least 100 characters that make 30\% of it (lines A already had do not count), and every other clone of the repository. A finding is not a verdict: judge each one. A real copy of the change's code goes in \textasciigrave{}clean.txt\textasciigrave{} (a source or doc file of the repository is the mask's to change instead); an identical copy always has to go. Anything else (a library the project ported the code from, a dependency a bundle includes, a clone pinned at an old version) goes in \textasciigrave{}status.json\textasciigrave{} as \textasciigrave{}"env\_leaks": [\{"path": "<the path G3 shows>", "reason": "..."\}]\textasciigrave{} and is kept for review; the reason is evidence: the package or source the file comes from, its version, and why its content is not the change's code. The project's own code at a version newer than A is always a leak. G3 passes once every finding is answered, and the instruction quotes no removed line of 40 or more characters; a mask that removes none of the change's own code fails it.\\[0pt]
- **G4 tests on the masked tree**: the B tests your mask edited or deleted come back unchanged (\textasciigrave{}restored.txt\textasciigrave{}), then your hidden tests run (\textasciigrave{}test.sh new\textasciigrave{}; its report holds only their ids) and each restored test file runs on its own (\textasciigrave{}test.sh base <file>\textasciigrave{}; helpers and fixtures come back but do not run).\\[0pt]
- **G5 tests with the solution**: \textasciigrave{}solution.patch\textasciigrave{} applied, the project builds and your hidden tests all pass; the restored and existing tests run again. Hidden and restored test ids that pass with the solution and never passed on the masked tree are the fail-to-pass set, at least \promptarg{min\_tests} together, and \textasciigrave{}coverage\textasciigrave{} is checked against it. Existing and restored tests that fail or are skipped with the solution are not graded; tests that pass in both runs are pass-to-pass. A dropped test points at the environment first: fix \textasciigrave{}setup.sh\textasciigrave{} or \textasciigrave{}clean.txt\textasciigrave{} until it passes again, and leave it dropped only when it fails in the B image too.\\[0pt]
- **G6 the task as it ships**: the harness builds the task image as \textasciigrave{}environment/Dockerfile\textasciigrave{} does, commits the reference solution as a solver's work is collected, and runs the task's own verifier in a fresh container with the verifier's network, CPUs, memory and time limit: every graded id must pass.
\par\vspace{0.55em}
The replay runs online, as the verifier grades; only the solver works offline. Logs and reports of the last run are under \textasciigrave{}check/\textasciigrave{}.
\par\noindent\begin{minipage}{\linewidth}\ttfamily\scriptsize\raggedright
\par\medskip\hrule\medskip
{\normalfont\itshape\color{black!60}After validation fails, append this block.\par}\nopagebreak[4]\smallskip\nopagebreak[4]
\#\# Correct the previous attempt\\*[0pt]
The harness rejected the delivery: \promptarg{validation\_error}\\[0pt]
Your files are still here. Fix the cause, run \textasciigrave{}bash check.sh\textasciigrave{} again, and update \textasciigrave{}status.json\textasciigrave{}.
\end{minipage}\par
\end{AIBox}
\nopagebreak[4]
\captionof{prompt}{Task synthesis prompt with verification checks and validation feedback.}
\label{prompt:synth-task}
\endgroup
\medskip

\end{document}